\documentclass{article}

\usepackage{PRIMEarxiv}

\usepackage[utf8]{inputenc} % allow utf-8 input
\usepackage[T1]{fontenc}    % use 8-bit T1 fonts
\usepackage{hyperref}       % hyperlinks
\usepackage{url}            % simple URL typesetting
\usepackage{booktabs}       % professional-quality tables
\usepackage{amsfonts}       % blackboard math symbols
\usepackage{nicefrac}       % compact symbols for 1/2, etc.
\usepackage{microtype}      % microtypography
\usepackage{lipsum}
\usepackage{fancyhdr}       % header
\usepackage{graphicx}       % graphics
\usepackage{listings} % for code
\usepackage{bm}
\usepackage[authoryear]{natbib}
\graphicspath{{media/}}     % organize your images and other figures under media/ folder
\usepackage{amsmath}
\usepackage{annotate-equations}
\usepackage{algorithm}
\usepackage{algpseudocode}
\usepackage{bbold}
\newcommand{\bX}{\boldsymbol{X}}
\newcommand{\bx}{\boldsymbol{x}}
\newcommand{\by}{\boldsymbol{y}}
\newcommand{\beps}{\boldsymbol{\epsilon}}
\newcommand{\bbeta}{\boldsymbol{\beta}}
\newcommand{\btheta}{\boldsymbol{\theta}}
\newcommand{\bpsi}{\boldsymbol{\psi}}
\newcommand{\bxi}{\boldsymbol{\xi}}
\newcommand{\bomega}{\boldsymbol{\omega}}
\newcommand{\bR}{\boldsymbol{R}}
\newcommand{\br}{\boldsymbol{r}}
\title{Prediction Intervals with Missing Covariates through Multiple Imputation
}

\author{
  Florian D. van Leeuwen$^\dagger$ \\
  Dept. of Methodology, Statistics \& Data Science \\
  University of Utrecht \\
  \texttt{f.d.vanleeuwen@uu.nl} \\
   \And
  Thom B. Volker$^\dagger$ \\
  Dept. of Methodology, Statistics \& Data Science \\
  University of Utrecht \\
  \texttt{t.b.volker@uu.nl} \\
   \And
   Stef van Buuren \\
   1. TNO - Netherlands Organization for Applied Scientific Research \\
   2. Dept. of Methodology, Statistics \& Data Science, University of Utrecht \\
   \texttt{stef.vanbuuren@tno.nl}
}

\begin{document}
\maketitle
\def\thefootnote{\dag}\footnotetext{These authors contributed equally to this work; the order was decided by a random number generator.}\def\thefootnote{\arabic{footnote}}

\begin{abstract}
Missing predictor values complicate both the development and deployment of prediction models. Imputation can offer a solution, but then a choice has to be made between single and multiple imputation. Single imputation suffices if only accurate point predictions are needed, but ignores uncertainty about the missing values such that uncertainty estimates around the predictions (prediction intervals) are miscalibrated. Multiple imputation does capture this uncertainty, but it is unclear how to pool the resulting predictions. 
We describe a workflow in which imputation models are trained on the development data and shipped with the prediction model, such that deployment cases are imputed consistently with the development data.
To pool the predictions, we offer a method to model the posterior predictive distribution directly as a mixture over the imputations, and obtain its quantiles with a fast bisection algorithm. 
Such an approach is needed, since the often used Rubin's rules yield miscalibrated prediction intervals when covariates are missing, even in large samples, because the predictive distribution is generally non-normal.
In simulations, the resulting intervals attain nominal coverage both marginally and conditionally on the missing data pattern, provided that the data are missing at random and the imputation and analysis models are approximately correct. 
This approach automatically widens the prediction intervals with the amount of missing information in each case, without requiring that the missingness mechanism is the same in development and deployment data.
The pooling procedure is implemented in the \texttt{R}-package \texttt{mice}.
\end{abstract}

% keywords can be removed

\section{Introduction}

Predictive analytics are increasingly important for clinicians, potentially supporting clinical decision-making.
However, in many settings, the uncertainty surrounding a point prediction may be as important as the point prediction itself.
For continuous outcomes, this uncertainty can be quantified through a prediction interval: a range of values that contains the unobserved outcome with a pre-specified probability. 
For example, consider predicting a baby's birth weight during pregnancy. 
A baby predicted to weigh 3,200 grams with a prediction interval of [2,900, 3,500] grams will very likely have a normal birth weight.
With the same prediction but a prediction interval of [2,200, 4,200] grams, however, a low birth weight cannot be ruled out, which may warrant closer monitoring of the baby's growth during the remainder of the pregnancy.

The importance of valid uncertainty estimation in prediction modeling has been increasingly recognized, as it aids informed and trustworthy decision-making \cite{abdar_review_2021}.
Valid uncertainty estimation is complicated by missing data, which are common in clinical practice: for some individuals, one or more predictors are unobserved. 
Even if the variance of the outcome given all predictors is constant, its variance given only the observed predictors depends on which predictors are missing and generally increases with the number of missing predictors.
\cite{le_morvan_linear_2020, zaffran_predictive_2024}.
Missing data thus induce heteroskedasticity, and individuals with more missing predictors should obtain wider prediction intervals. 

For parametric models, such as the generalized linear model family, a prediction interval can typically be calculated straightforwardly as a function of the model likelihood. More generally, Dewolf et al. discuss many procedures for obtaining prediction intervals for Bayesian and non-parametric regression models \cite{dewolf_valid_2023}. However, none of these methods straightforwardly adapt to missing data, in the sense that predictive uncertainty does not automatically scale with the amount of missing data. If the unobserved values have predictive power for the outcome of interest, missing data introduces additional uncertainty about the outcome that must be incorporated in the prediction interval \cite{zaffran_predictive_2024}. A robust prediction model should thus be able to incorporate the uncertainty around the missing values and propagate this into the prediction interval.

Currently, an approach commonly used for adjusting prediction intervals is conformal prediction \cite[for an introduction, see, e.g.,][]{angelopoulos_gentle_2022, shafer_tutorial_2008}, which constructs distribution-free prediction intervals and can be used specifically for missing data \cite[e.g.,][]{zaffran_conformal_2023, fan_conformal_2026}. These approaches, however, assume that the missingness mechanism is the same when the model is developed and when it is deployed. We consider this rather restrictive, as we cannot be sure about the missingness mechanism for new cases. An alternative is the "pattern-submodel" approach, which fits a distinct prediction model for each subset of cases with the same missing data pattern (i.e., with the same set of incomplete predictors) \cite{saar-tsechansky_handling_2007, hoogland_handling_2020, fletcher_mercaldo_missing_2020}. However, this strategy requires that many prediction models are fitted if there are many different missing data patterns, potentially leaving only a small number of observations per pattern (sharing model information is possible, see \cite{stempfle2023sharing}). As such, the approach is susceptible to overfitting, and might even be impossible to apply when unseen cases come with a previously unobserved missing data pattern. 

We offer a different approach by means of multiple imputation. Rather than replacing each missing value with a single most plausible value under some model (e.g., the (conditional) mean), as single imputation typically does, multiple imputation generates multiple plausible values for each missing observation from the (posterior) predictive distribution. In a parameter-estimation framework, single imputation has been widely criticized because it cannot propagate uncertainty that is due to unobserved information in a data set \cite{little_statistical_2019, rubin1987}. In a prediction context, it has been shown that almost all single imputation methods can yield unbiased predictions if coupled with a sufficiently expressive prediction model \cite{le_morvan_whatsa_2021}. However, in the context of uncertainty quantification, unbiased predictions alone are not sufficient. Multiple imputation has been developed explicitly for the sake of propagating uncertainty to downstream analyses and is known to produce valid uncertainty estimates for estimated parameters in inferential settings \cite{rubin1987, van_buuren_flexible_2018, little_statistical_2019}. At the same time, the validity of multiple imputation based uncertainty quantification in a prediction setting has, to the best of our knowledge, not been evaluated.

In this work, we study how valid prediction intervals can be constructed when missing predictors are handled by imputation in a linear regression setting. We show that multiple imputation provides a natural way to incorporate missing data uncertainty into prediction intervals. We discuss why a naive pooling strategy based on Rubin's rules \cite{rubin1987} can yield miscalibrated prediction intervals, even if the imputation model is correct. As an alternative, we show that treating the posterior predictive distribution of the unobserved deployment cases as a mixture over imputations, as suggested by \cite{zhou_bayesian_after_imputation_2010, rashid_mixtures_2015} for parameter estimates, gives rise to an approximate Bayesian procedure that yields calibrated prediction intervals. Through simulations, we show that Rubin's rules yield miscalibrated prediction intervals when the predictive distribution is non-normal, while the mixture approach yields a procedure with nominal prediction interval coverage both marginally and conditionally on the missing data pattern, even if that pattern has not been observed in the development data. Finally, we provide an efficient implementation of the procedure for the linear model in the \texttt{R}-package \texttt{mice} \cite{mice} with negligible computational cost relative to the imputation procedure itself.

In the upcoming sections, we first discuss the background of single and multiple imputation, and review the workflow related to prediction problems complicated by missing data. Second, we describe a workflow in which imputation models are trained on the development data and shipped with the prediction model, so that deployment cases are imputed consistently with the development data, and explain how prediction intervals can be obtained from multiply imputed data. Third, we evaluate the performance of the multiple imputation-based prediction intervals in a simulation study and compare them with Rubin's pooling rules and single imputation. Fourth, we illustrate the procedure in a clinical empirical example. Fifth and finally, we review our findings and connect them to conformal procedures to construct prediction intervals.

\section{Problem setting} \label{sec:problem}

Consider the setting where the aim is to predict outcomes $\by = (y_1, \dots, y_n)^T$ from features $\bX = (\bx_1, \dots, \bx_n)^T$, where each $\bx_i = (1, x_{i1}, \dots, x_{ip})^T$ is a vector containing an intercept and observation $i$'s scores on $p$ predictor variables.
Throughout, assume $\by = \bX\bbeta + \beps$, where $\bbeta$ is a vector of regression coefficients and $\beps \sim \mathcal{N}(0, \sigma^2 \boldsymbol{I}_n)$ (let $\btheta = (\bbeta, \sigma^2)$).
The model is trained on development cases and used to predict deployment cases. We assume that development and deployment cases are exchangeable. 
To avoid notational clutter, we denote the unseen test (deployment) observation without indexing $(\bx, y)$.\footnote{A more conventional notation would be to denote the test cases $(\bx, y) = (\bx_{n+1}, y_{n+1})$, but this quickly interferes with notation for observed and missing components. We therefore drop the index $n+1$ and hope this does not confuse the reader.}
Under the assumptions stated so far, and with an uninformative (independence Jeffreys) prior on the model parameters $\btheta$, as is common in the missing data literature, we obtain a posterior predictive distribution
\begin{align} \label{eq:ppd}
\begin{split}
p(y \mid \bx, \bX, \by) &= \int p(y \mid \bx, \btheta) p(\btheta \mid \bX, \by) d\btheta \\
&= t_{n-p-1}(\bx^T \hat \bbeta, s^2),
\end{split}
\end{align}

where $s^2 = \hat \sigma^2(1 + \bx^T (\bX^T \bX)^{-1} \bx)$ and $\hat \bbeta$ and $\hat \sigma^2$ denote the standard unbiased ordinary least squares estimates \cite[e.g.,][p~.357]{bda2013}.
Notably, this posterior predictive distribution coincides with a standard frequentist prediction interval \cite[e.g., ][]{neter_applied_1996, rencher_methods_2012}, and is thus calibrated from a frequentist point of view \cite{rubin1987}.
That is, from this posterior predictive distribution, the $1-\alpha$ posterior interval can be computed that obtains nominal frequentist coverage under the stated assumptions. Here coverage indicates the proportion of cases where the true value falls into the interval; this should be equal to $1-\alpha$. 

\subsection{Missing data}

Prediction problems are commonly complicated by missing data. 
Such missing data can have many causes, such as faulty measurement instruments, drop-out, or non-response \cite{van_buuren_flexible_2018}.
To denote the missing data, let us introduce a response indicator matrix $\bR$ with entries $r_{ij} = 1$ if the corresponding value $x_{ij}$ is observed, and $r_{ij}=0$ otherwise (where $j = 1, \dots, p$ indexes the variables).\footnote{Some authors use a missingness indicator rather than a response indicator, which is defined as $\boldsymbol{M} = 1 - \bR$.}
With slight abuse of notation, let $\bX = (\bX_\text{obs}, \bX_\text{mis})$.
Missingness in the deployment data is denoted analogously, with response indicator $\br$ and predictors $\bx = (\bx_\text{obs}, \bx_\text{mis})$. 
Throughout, we focus on the case where missing data are confined to the predictor values $\bX$ and $\bx$ only, for two reasons.
First, if missingness occurs in the outcome, it is not possible to evaluate the performance of the prediction model for those cases with $y_i$ missing.
Second, cases with $y_i$ missing at random provide no information for the regression of $y_i$ on $\bx_i$ if the predictors are completely observed.
If both the outcome and some of the predictor values are missing, the cases with the outcome missing can provide some information for the regression parameters of interest, by yielding slightly better imputations for cases with the outcome observed but some of the predictors missing \cite{little_regression_1992}.

Furthermore, we assume throughout that the data are missing at random (MAR) in the sense of Rubin \cite{rubin_inference_1976}.
That is, the probability of a value being missing is allowed to depend on observed data, but not on unobserved data after conditioning on the observed data.
This assumption incorporates missing completely at random (MCAR), where missingness does not depend on any data, but differs from a missing not at random (MNAR) mechanism, which allows the probability of a missing value to depend on unobserved data \cite[see][]{little_assumptions_2021}. 
The distinction between MAR and MNAR is clear in terms of statistical properties, but it may not always be evident in practice.
If there are unobserved variables that only have a minor effect on the missingness probability, then strictly speaking we are in the MNAR scenario even though adding these variables, leading to MAR, might not meaningfully alter the imputations. 
Either way, a good starting point for a method that deals with missing data is to ensure that it holds for MAR because if a method performs poorly under MAR, it will perform worse under MNAR \cite{van_buuren_flexible_2018}. 
In a prediction setting, MAR has an asymmetric implication that is central to this paper.
Missingness in the development data may depend on the outcome variable, while missing values in the deployment cases are not allowed to depend on the outcome, because the outcome is unobserved for these cases (we formalize this in Appendix \ref{App:A}).
%That is, for the development cases with $y_i$ observed, missingness may depend on the value taken by $y_i$, while for deployment cases, missing values may not depend on the unobserved value $y$.
For single imputation, missingness may not depend on the outcome in either development or deployment set. 
In general, the results in Appendix \ref{App:A} show that it is not required that the missingness mechanism is the same between development and deployment data, as long as the data are MAR in both data sources.
Hence, the exchangeability assumption only concerns the distribution of the complete development data $(\bX, \by)$ and deployment data $(\bx, y)$, but not the missingness masks $\bR$ and $\br$ for the development and deployment data, respectively.
%Finally, we note that it is possible to deal with MNAR data in a prediction context by training different models for each missing data pattern \cite{fletcher_mercaldo_missing_2020}, or, alternatively, by including indicator variables for each missing datum that can be interacted with the zero-imputed covariates, which yields equivalent point predictions.
%This approach, however, does assume transportability of the missingness mechanism, as the response indicator is directly used as a predictor for the outcome. 

\subsection{Imputation of missing data}

In prediction contexts, two strategies are typically considered for imputing missing data.
First, we can consider a deterministic, single imputation (SI) procedure, where the missing values are replaced by predicted values from some model.
This method is also known as regression imputation or conditional mean imputation \cite{little_statistical_2019, yates_analysis_1933}.
Formally, we learn an imputation model $\hat{g}$ that allows us to generate predictions for the unobserved values $\hat \bX_\text{mis} = \hat g(\bX_\text{obs})$. 
This approach encompasses mean or median imputation, as simple variants, as well as using prediction models to create imputations \cite[e.g.,][]{missforest}.
This model can be a linear regression model, such that $\hat g(\bX_\text{obs}) = \bX_\text{obs} \hat{\boldsymbol{\gamma}}$, or a more flexible prediction function \cite[e.g.][]{grzesiak_we_2025}.
If missingness occurs in multiple variables, a different prediction model $\hat g_j$ can be learned for each variable with missing values.
Imputations can be generated from these different models, where imputations on variables $\bX_{-j}$, with $j$ being an indicator for an predictor, may be used to generate imputations with model $\hat g_j$. 
Potentially, one can iterate between the imputation models such that the imputations converge towards their conditional expectations under the model and the observed data as implemented in the \textit{mice} algorithm \cite{mice}.
We denote the single imputed data $\tilde \bX_\text{SI} = (\bX_\text{obs}, \hat \bX_\text{mis})$.

The second imputation procedure that is commonly used to deal with missing values in prediction workflows is multiple imputation.
Rather than imputing a single value, the idea of multiple imputation is that plausible values are stochastically generated from their posterior predictive distribution.
That is, we attempt to learn the posterior predictive distribution $p(\bX_\text{mis}| \bX_\text{obs}, \by)$ and denote the learned model $\hat p(\bX_\text{mis} | \bX_\text{obs}, \by)$.
From this learned distribution, we can sample new values that replace the missing values. 
Note here that in contrast to the single imputation methods, the imputations are generated conditional on the outcome $\by$, in addition to the remaining covariates.
Because imputations are drawn from their posterior predictive distribution, effectively $m$ different imputation models are trained, each indexed by a set of model parameters drawn from their posterior distributions.
%This approach accounts for the fact that the "true" distribution of the missing data is unknown, and must be estimated from the data. 
In the deployment stage, where the outcome $y$ is unavailable, we treat the unobserved outcome as a missing value that is also imputed. We return to this issue below.

Different models can be used to generate the imputations.
Some approaches attempt to learn the joint distribution of all missing values conditional on the observed values, and draw imputations from this single joint model \cite{yoon2018gain, jomo}.
Other approaches construct a different model for each variable that is subject to missingness.
Using this approach, imputations are drawn from the conditional distribution $p(\bX_{j,\text{mis}}|\bX_{j, \text{obs}}, \bX_{-j}, \by)$ for every variable. 
This procedure is commonly known as sequential regressions or fully conditional specification \cite{van_buuren_flexible_2018}.
The main advantage of the latter approach is its flexibility, which allows one to specify different model classes for different variables.
As such, it is less restrictive than having to define a single model for the joint distribution of the missing data.
After imputing the data $m$ times with independent draws from the imputation models, we have a set of $m$ completed data sets $\tilde \bX_\text{MI} = (\tilde \bX_{(1)}, \dots, \tilde \bX_{(m)})$.

Single and multiple imputation differ in several important theoretical and practical aspects. 
The rationale behind single imputation is that, while we cannot be sure about the true values of an incomplete record, we can approximate the missing values by the best possible predictions of the missing values.
As such, the imputation error (e.g., the mean squared error) is as small as possible, in the sense that the imputations are as close to the unknown underlying values as possible, given the model and the observed data.
Multiple imputation explicitly accounts for the fact that one can rarely be certain about the true but unobserved values.
This uncertainty is thus not discarded, but rather acknowledged explicitly by drawing multiple plausible values from the posterior predictive distribution of the missing data, leading to higher distributional similarity with the complete data than single imputation. 
Moreover, since the distribution of the missing values is itself estimated from the observed data, the uncertainty around the imputation model is also taken into account, which is commonly referred to as "proper" imputation \cite[e.g.,][]{rubin1987, schafer1997}.

Single imputation appears more practical at face value, as only a single imputed data set will be constructed. 
This seemingly simplifies downstream tasks, and is more computationally and memory efficient. 
Multiple imputation always requires that these tasks are executed multiple times.
Standard software cannot always deal with such multiply imputed data and tailor-made pipelines are often required, for example, to perform internal validation techniques such as cross-validation.
However, when uncertainty estimates of downstream tasks are of interest, multiple imputation is often superior, as variance estimates accounting for missing data uncertainty can be readily estimated.
Single imputation, on the other hand, requires ad hoc adjustments for variance estimates \cite{schafer2000inference}, or computational solutions such as bootstrapping.
When combined with standard internal validation techniques, this may become infeasible because the number of repetitions increases multiplicatively, defeating most advantages of single imputation.
Counterintuitively, single imputation can be less efficient from a statistical perspective, resulting in larger sampling variance for the model parameters than one would obtain through multiple imputation \cite{little_regression_1992}.

Finally, we remark that multiple imputation requires that the outcome variable is included in the imputation model.
By drawing the imputations for the missing values from their posterior predictive distributions, not including the outcome in the imputation model results in random draws that are independent of the outcome conditional on the predictors. 
When the outcome variable is not available, which is inevitable in a deployment setting where the goal is to predict the outcome of interest, it can be considered a missing value that is imputed alongside the missing predictors.
Single imputation does not require that the outcome is included in the imputation model. 
Including the outcome variable in single imputation procedures biases regression parameters \cite{dagostino_mcgowan_why_2024, little_regression_1992} and worsens out-of-sample predictions \cite{sisk_imputation_2023}.

\subsection{Imputation in development and deployment stages}

For the application of a prediction model, two phases can be distinguished: a development and a deployment phase.
In the development phase, all actions related to training the prediction model are undertaken.
This entails the necessary pre-processing steps of the data, such as transformations of variables, as well as imputing the missing data. 
Additionally, the prediction model is trained, in the sense that parameter values are learned and model selection is carried out, often through some internal validation procedure.
In the deployment phase, one applies the trained prediction model to new, unseen cases, intending to predict the unobserved outcome for these cases. 
Because prediction models should be applicable when deployment cases come in one instance at a time, pre-processing and imputation have to be performed using parameters learned from the development data. 
Hence, one can consider the prediction model, which includes all of the pre-processing steps undertaken in the development phase, fixed.

Under this set-up, missing data can occur according to four different scenarios.
Trivially, both development and deployment data can be complete, in which case no imputation is required. 
Usually, however, it cannot be known a priori whether or not any of the values in the deployment data will be unobserved. 
That is, even if there is no missingness in the development data, missing data may occur at deployment, for instance because a measurement instrument fails.
It is therefore prudent to prepare for missing data in the deployment phase when building prediction models. 
Even in the case of completely observed development data, imputation models should thus be shipped with the prediction models such that missing values can be imputed in the deployment phase.

Alternatively, missing data may occur in the development data, while the deployment data are completely observed.
In fact, in many settings it is quite likely that some deployment cases are completely observed, simply because the missing data mechanism is probabilistic. 
In such cases, solving the missing data problem is required before a prediction model can be developed, for which imputation can be applied. 
Finally, missing data may occur in both phases of development and deployment.
In this case, the imputation model can be trained on the development data, and applied to both the development and deployment data. 
In all three scenarios with missing data, both single and multiple imputation can be applied. 
We briefly discuss this in the next two subsections.

\subsubsection{Development stage}

\begin{figure}
    \centering
    \includegraphics[width=0.9\linewidth]{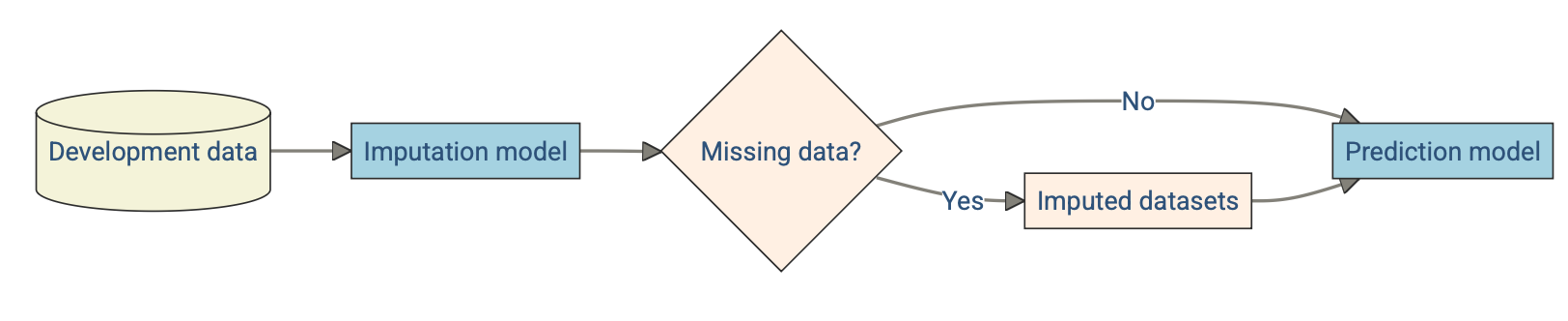}
    \caption{Predicting with missing data workflow for development stage.}
    \label{fig:workflow1}
\end{figure}

Instances of missing data in the development data must be imputed before a prediction model can be trained, assuming the prediction model does not handle missing values internally. 
To do this, the development data can first be used to develop an imputation model that can directly be used to impute missing values in the development data (Figure \ref{fig:workflow1}).
Note, here, that if internal validation is applied, training the imputation model should be considered part of the validation procedure. 
That is, to obtain a realistic indication of out-of-sample performance, the imputation model should be trained on a subset of the development data on which the prediction model is also trained, after which it can be applied on a hold-out set. 
Eventually, both the imputation model and the prediction model can be re-trained on the entire data set. 
While not all imputation software is equipped to fit imputation models on a training set and apply the learned models on a hold-out set, this is possible with, for example, the \texttt{R}-package \texttt{mice}\footnote{This does currently entail that the development data needs to be available during the deployment phase.} \cite{mice} and the \texttt{Python} library \texttt{scikit-learn} \cite{scikit-learn} although they differ in the options for multiple imputation methods. 

With single imputation, the imputation function $\hat g(\bX_\text{obs})$ is estimated and immediately applied on the development data, rendering the imputed predictor data $\tilde \bX = (\bX_\text{obs}, \hat \bX_\text{mis})$. Every missing datum is thus replaced by its prediction under the imputation model.
The single imputed predictor data $\tilde \bX$ can subsequently be used to fit the regression model, yielding a single set of model parameters $\hat \btheta_\text{SI}$.
When using multiple imputation, the workflow is very similar, except that $y$ needs to be included in the imputation model. With MI, $m$ draws of imputation model parameters are obtained from the development data.
Subsequently, for every missing value, a replacement value is randomly drawn from each of the $m$ imputation models, yielding $m$ distinct imputed development predictor sets ($\tilde \bX_{(1)}, \dots, \tilde \bX_{(m)}$). 
Subsequently, the prediction model should be trained on each of these $m$ imputed data sets, and ultimately $m$ prediction models with parameters $\hat \btheta_\text{MI} = (\hat \btheta_{(1)}, \dots, \hat \btheta_{(m)})$ should be made available next to the imputation model.

When there are no missing values in the development data, one should consider whether missing values are likely to occur during deployment. 
In that case, an imputation model should be deployed alongside the prediction model. It can simply be trained on the complete data to obtain an estimator of the conditional distributions of the features.
The assumptions of MAR and exchangeability of the complete data allow us to model the missing values in the deployment data using a model constructed in the development data, regardless of the fact that the missingness mechanism may be different in the deployment data.
If the development data are completely observed, only a single prediction model needs to be developed, regardless of whether single or multiple imputation will be used to treat missing values in the deployment data. 
That is, the prediction model does not depend on the trained imputation model, contrary to when missing values are imputed in the development data.

\subsubsection{Deployment stage}

\begin{figure}
    \centering
    \includegraphics[width=0.9\linewidth]{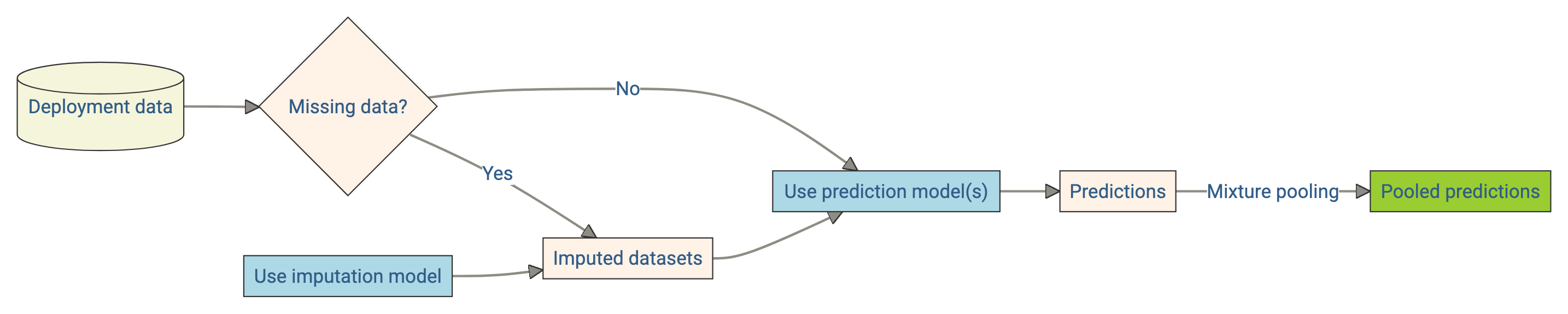}
    \caption{Predicting with missing data workflow for deployment stage. Single imputation does not require any pooling. If there are no missing values in the deployment set but there were missing values during development, pooling still has to be used.}
    \label{fig:workflow2}
\end{figure}

In the deployment stage, the goal is to predict the unobserved outcome for cases that have not been part of the development pipeline. 
Hence, all pre-processing steps are considered fixed, the imputation model can be deployed, and so can the prediction model(s).
This workflow is schematically depicted in Figure \ref{fig:workflow2}.
If the deployment data are completely observed, no imputation needs to be performed, and the prediction model(s) can be applied directly.
Obviously, if there was no missing data in the development data, only a single prediction model was developed, and a single prediction is produced for each observation in the deployment data.
If there was missing data in the development data, but not in the deployment data, no data need be imputed in the deployment stage.
However, depending on whether single or multiple imputation was used in the development stage, either a single prediction model or multiple prediction models exist.
These produce either a single prediction $\hat y$ or multiple predictions $(\hat y_{(1)}, \dots, \hat y_{(m)})$, that can be pooled into a single prediction (as discussed in the next section).

If there is missing data in the deployment data, the existing imputation models can be applied.
In the case of single imputation, this produces a single imputed predictor set $\tilde \bx_\text{SI} = (\bx_\text{obs}, \hat \bx_\text{mis})$.
Subsequently, the imputed predictors are input for the trained prediction model, again yielding a single prediction $\hat y_\text{SI}$ for each observation in the deployment data.
For multiple imputation, each observation with missing values is imputed once from each imputation model, yielding $m$ completed predictor sets $\tilde \bx_\text{MI} = (\tilde \bx_{(1)}, \dots, \tilde \bx_{(m)})$, where each imputed value is a random draw from the posterior predictive distribution of the missing data based on the observed data.
If the development data were completely observed, the single prediction model that exists can be applied to each imputed data set, yielding $m$ different predictions, due to the different imputed values in the predictors. 
If the development data were partly unobserved, the $m$ prediction models can be applied to their corresponding imputed deployment observations, again producing $m$ different predictions that can be pooled as explained further in the next section. 

\section{Pooling predictions with missing data}

We have now shown how a prediction model should be created within the context of missing data. The question remains how to use the imputed datasets to obtain a single predictive value and a single prediction interval. In this section, we describe how point predictions and prediction intervals are obtained from the imputed deployment data. 
For single imputation, this workflow is straightforward.
The trained prediction model is applied on the single imputed predictor set, yielding a single point prediction 
\begin{equation}
    \hat y_\text{SI} = \tilde \bx_\text{SI}^T \hat \bbeta_\text{SI}.
\end{equation}
A naive prediction interval can be calculated by constructing a standard $(1-\alpha)\cdot100$ percent $t_{n-p-1}(\hat y_\text{SI}, \hat s^2_\text{SI})$-based interval around this point prediction, based on the notation in Section \ref{sec:problem}, with $\hat s^2_\text{SI} = \hat \sigma^2_\text{SI}(1 + \tilde \bx_\text{SI}^T(\tilde \bX_\text{SI}^T \tilde \bX_\text{SI})^{-1} \tilde \bx_\text{SI})$, and $\hat \sigma_\text{SI}^2$ denotes the residual variance estimated from the single imputed data.
However, this interval ignores the uncertainty about the imputed values with two consequences.
First, the presence of missing data will introduce heteroskedasticity in the residual variance of $y$, in the sense that each missing data pattern will have its own (potentially non-constant) pattern-specific residual variance \cite{zaffran_predictive_2024}.
The estimated residual variance $\hat \sigma^2_\text{SI}$ that is obtained from the development data, will be the average residual variance over the missing data patterns in the development data, which can be fine for the marginal coverage but is not valid for the conditional coverage.
Second, if the predictors are not normally distributed, the distribution of $y - \hat y_\text{SI}$ given the observed data will no longer be $t$-distributed.
As we show empirically in the next section, this leads to miscalibrated prediction intervals.

With multiple imputation, the $m$ imputed deployment cases and the $m$ fitted prediction models together approximate the posterior predictive distribution:
\begin{align} \label{eq:ppd-obs}
\begin{split}
p(y \mid \bx_\text{obs}, \bX_\text{obs}, \by) &= \iint p(y \mid \bx_\text{obs}, \bx_\text{mis}, \bX_\text{obs}, \bX_\text{mis}, \by)  ~\times  
\\ & \qquad p(\bx_\text{mis} \mid \bx_\text{obs}, \bX_\text{obs}, \bX_\text{mis}, \by) p(\bX_\text{mis} \mid \bX_\text{obs}, \by) ~ d\bX_\text{mis} d\bx_\text{mis}.
\end{split}
\end{align}
That is, the posterior predictive distribution of $y$ with missing data equals the posterior predictive distribution with imputed data, averaged over the imputation distributions of the missing development and deployment data.
Under the previously stated assumptions, the posterior predictive distribution of $y$ given the completed data remains $t_{n-p-1}$,\footnote{Technically, we also require an assumption on independence between the prior distributions of the outcome model and the covariate imputation model.}
while the posterior predictive distributions of the missing data depend on the selected imputation models.

As such, we can approximate the posterior predictive distribution of $y$ given the observed data through multiple imputation as
\begin{equation} \label{eq:mixture}
p(y \mid \bx_\text{obs}, \bX_\text{obs}, \by) \approx
\frac{1}{m} \sum_{j=1}^m t_{n-p-1} (y \mid \tilde \bx_{(j)}^T \hat \bbeta_{(j)}, \hat s^2_{(j)}),
\end{equation}
where $\hat s_{(j)}^2 = \hat \sigma^2_{(j)}(1 + \tilde \bx_{(j)}^T(\tilde \bX_{(j)}^T \tilde \bX_{(j)})^{-1} \tilde \bx_{(j)})$. 
We remark once more that $\tilde \bx_{(j)}$ and $\hat \bbeta_{(j)}$ are tied through their reliance on the same draw of the imputation model parameters. 
Accordingly, a point prediction can be obtained as 
\begin{equation}
\hat y_\text{MI} = \frac{1}{m} \sum_{j=1}^m \tilde \bx_{(j)}^T \hat \bbeta_{(j)}.
\end{equation}
To construct a prediction interval, one might naively apply Rubin's rules \cite[][which are described for prediction errors under the normal model in Appendix \ref{App:B}]{rubin1987} to obtain the variance of the posterior predictive distribution and approximate this distribution using a single $t$-based distribution with adjusted degrees of freedom. 
For Rubin's rules to work well, it is required that the distribution of $\hat y_{(j)}$ remains approximately normal or that the between-imputation variance of $\hat y_{(j)}$ is small relative to the residual variance\footnote{One could argue that it is not the distribution of $\hat y_{(j)}$ but the distribution of $y$ conditional on the observed data that matters for the validity of the prediction interval. However, if the distribution of $\hat y_{(j)}$ is approximately normal, the posterior predictive distribution regarded as a mixture over the imputations will be approximately normal under the current assumptions.}.
Such assumptions can be hard to satisfy in general. 

\begin{figure}
    \centering
    \includegraphics[width=\linewidth]{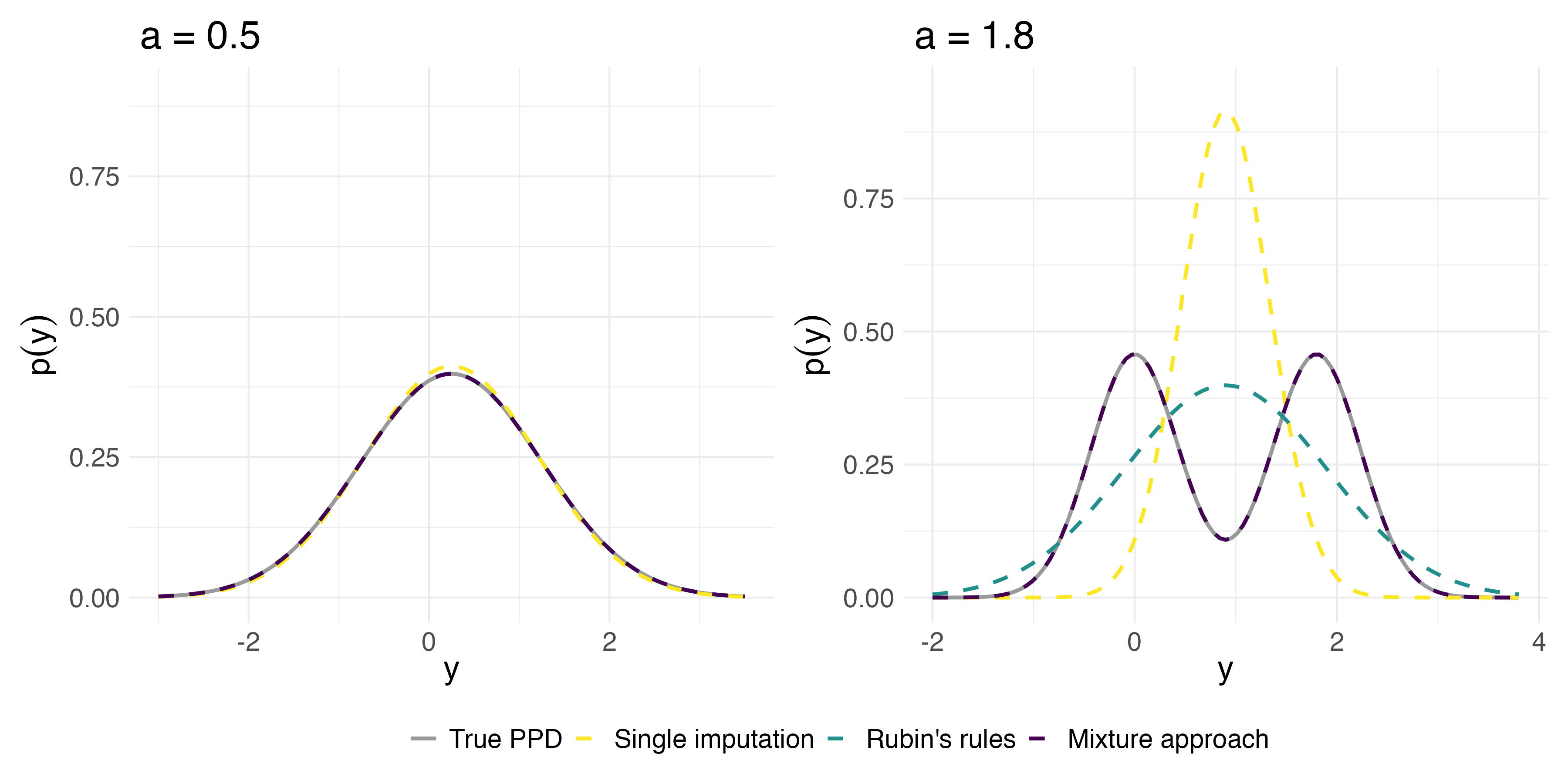}
    \caption{The posterior predictive distribution for the true marginal distribution $p(y)$, single imputation and the two pooling approaches with an infinitely large number of development samples and an infinitely large number of imputations, for a regression coefficient of $a = 0.5$ on the left and $a = 1.8$ on the right.}
    \label{fig:illustration}
\end{figure}

A simple example illustrates the problem with single imputation and Rubin's rules. 
Consider development data with a single Bernoulli-distributed binary covariate, $\bx \sim \mathcal{B}(0.5)$, and a continuous outcome $\by \sim \mathcal{N}(a \cdot \bx, 1-a^2/4)$.
The deployment data $(x, y)$ are exchangeable with the development data, except that $x$ is unobserved according to a MAR mechanism (and thus MCAR, since $y$ is likewise unobserved).
The goal is to predict $y$, as well as to construct a valid prediction interval. 
For simplicity, assume that the size of the development data is large enough to estimate $a$ and the parameters of the imputation model, in this case the Bernoulli parameter, without error.
Then, single imputation, where $x$ is imputed with its mean, yields a predictive distribution for $y$ equal to $\hat p_\text{SI}(y) = \mathcal{N}(0.5 \cdot a, 1-a^2/4)$, while Rubin's rules yield $\hat p_\text{RR}(y) = \mathcal{N}(0.5 \cdot a, 1)$, and the mixture-based approximation of the posterior predictive distribution equals $\hat p_\text{MI}(y) = 0.5 \cdot \mathcal{N}(0, 1-a^2/4) + 0.5 \cdot \mathcal{N}(a, 1-a^2/4)$.
We illustrate the setting for $a = 0.5$ and $a = 1.8$ in Figure \ref{fig:illustration}.
For a small value of the regression coefficient, the uncertainty due to missing data is small relative to the residual variance, and all approaches provide a reasonable approximation to the posterior predictive distribution.
However, when the value of $a$ grows large, the distribution of $y$ becomes increasingly bimodal.
Single imputation and multiple imputation with Rubin's rules produce a symmetric Gaussian approximation centered around $0.5 \cdot a$, which yields anti-conservative and conservative prediction intervals, respectively. 
Approximating the posterior predictive distribution using the mixture approach is exactly right and will thus yield nominal coverage of the prediction interval.
This illustration shows that the miscalibration of single imputation and Rubin's rules persists even as $n \to \infty$ and $m \to \infty$. 
Unlike the posterior distribution of a model parameter, which typically becomes approximately normal as the sample size increases, the predictive distribution does not necessarily converge to a normal distribution.
In the next section, we evaluate finite sample performance of all three methods. 

The explicit form of the posterior predictive distribution can be used directly to obtain a prediction interval. 
Since the posterior predictive distribution is a mixture of $t$-distributions over the imputed data, it is straightforward to obtain a $(1-\alpha)\cdot100$ percent prediction interval. 
First, it is possible to sample from the posterior predictive distribution by sampling from each imputed data $t$-distribution directly.
The collection of posterior predictive samples over the imputations can be regarded as direct draws from the posterior predictive distribution. 
Such an approach to inference with multiply imputed data has been discussed by \cite{zhou_bayesian_after_imputation_2010}, and has been further analyzed in the context of mixtures of $t$-distributions for model parameters by \cite{rashid_mixtures_2015, phillips2026a}.
Yet, sampling from the posterior predictive distribution in each imputed data set for potentially large sets of deployment cases can be computationally demanding and adds an additional Monte Carlo component by sampling from each imputed data $t$-distribution.
Alternatively, it is possible to evaluate the $[\alpha/2, 1-\alpha/2]$-quantiles of the posterior predictive distribution directly, which does not reduce imputation uncertainty but does remove the Monte Carlo error associated with drawing from each imputed data $t_{n-p-1}$-distribution.

The $\tau$-quantile of the posterior predictive distribution is the threshold $T_\tau$ such that $\Pr(y \leq T_\tau \mid \bx_\text{obs}, \bX_\text{obs}, \by) = \tau$.
This value can be estimated by the threshold $\hat T_\tau$ that solves
\begin{equation} \label{eq:cum-ppd}
\frac{1}{m} \sum_{j=1}^m F_{n-p-1}
\Bigg(\frac{\hat T_\tau - \tilde \bx_{(j)}^T\hat \bbeta_{(j)}}{\hat s_{(j)}}\Bigg)
= \tau,
\end{equation}
where $F_{n-p-1}$ denotes the cumulative distribution function of the standard $t$-distribution with $n-p-1$ degrees of freedom. 
A $(1-\alpha) \cdot 100\%$ prediction interval follows from $\tau = \alpha/2$ and $\tau = 1-\alpha/2$.
Since the cumulative distribution function is strictly increasing, the solution $\hat T_\tau$ is unique and lies between the smallest and largest component $\tau$-quantiles found with the imputed data.
The largest and smallest component $\tau$-quantiles thus provide a natural starting point for a bisection algorithm, which is described in more detail in Appendix \ref{App:C} and implemented in the \texttt{R}-package \texttt{mice}.
Zhou and Reiter \cite{zhou_bayesian_after_imputation_2010} remark that constructing the posterior distribution as a mixture over imputations requires a larger number of imputations than is typically required for pooling using Rubin's rules. 
Our simulations, presented in Section \ref{sec:sims}, suggest that reasonable results can be obtained with at least 20 imputations.
Finally, we remark that the same procedure can be applied to any prediction model that allows us to obtain quantiles of the posterior predictive distribution in each imputed data set, such as quantile regression, but also to tabular foundation models. 
We illustrate the procedure for quantile regression in Appendix \ref{App:D}.

\section{Simulation study}

We evaluate the validity of the prediction intervals for single and multiple imputation in a simulation study. 
We distinguish between two simulation settings.
In the first set of simulations, all predictors are generated according to a five-dimensional multivariate normal distribution $\bX \sim MVN(\boldsymbol{0}, \Sigma)$. 
The covariance matrix is such that each predictor has variance $\sigma^2_{\bX_p} = 1$ and all predictors have common covariance that we vary between simulations $\rho_{\bX_p \bX_{p'}} \in \{0.25, 0.5, 0.75\}$. 
We generate the outcome from a normal distribution $\by \sim \mathcal{N}(\bX \bbeta, 1-R^2)$. 
All elements of $\bbeta$ are identical and specified such that the marginal variance of the outcome variable equals $\sigma^2_{\by} = 1$. 
The proportion explained variance varies according to $R^2 \in \{0.2, 0.5, 0.8\}$. 
In the second set of simulations, we combine a standard normally distributed predictor and a binary predictor with biserial correlation $\rho_{\boldsymbol{X}_1, \boldsymbol{X}_2} \in \{0.25, 0.5, 0.75\}$ and marginal probability per class $\Pr(\bX_2 = 0) = \Pr(\bX_2=1) = 0.5$. 
The regression coefficients are set such that $\bX_1$ always has a small effect and the effect of $\bX_2$ increases such that we obtain the same set of proportion explained variance values as used in the first simulations (i.e., $\bbeta = [0.1, \beta_2]^T$).
This second set of simulations allows us to distinguish between the performance of Rubin's rules and the mixture approach, when the assumptions required for Rubin's pooling rules are not met.
In both simulations, we consider three different sizes of the development set $N_\text{dev} \in \{100, 200, 500\}$, the size of the deployment set is always fixed at $N_\text{dep}=1000$.
The complete data are exchangeable between development and deployment data. See Table \ref{tab:my-table2} for an overview of the simulation conditions in both settings.

\begin{table}[h]
\centering
\begin{tabular}{ll}
\toprule
\textbf{Parameter} & \textbf{Conditions} \\ 
\midrule
Development sample size & 100, 200, 500 \\
Deployment sample size & 1000 \\
$R^2$ &  0.2, 0.5, 0.8 \\
$\rho$ & 0.25, 0.5, 0.75\\
Proportion missing & 0.35, 0.7 \\
Number of imputations & 10, 20, 50 \\
Location of missing values & Development, Deployment, Both \\
\bottomrule
\end{tabular}
\caption{Simulation conditions for both settings with a fully factorial design in which each specification is repeated 500 times. For the simulations with continuous predictors, we additionally vary whether the outcome is included or excluded in the imputation models, and whether the missing data can depend on the outcome $y$ (implying MNAR).}
\label{tab:my-table2}
\end{table}

The missing data occur according to a missing at random mechanism where missingness depends on the completely observed predictors for that pattern, implemented through the \texttt{ampute}-function in \texttt{mice} \cite{schouten_ampute_2018}.
We consider two different missingness proportions $\pi_\text{miss} \in \{0.35, 0.70\}$ (i.e., the proportion of cases with at least one missing predictor).
In the multivariate normal simulations, we consider four different missing data patterns with incremental levels of missingness. 
Specifically, $\bX_1$ is always observed, and missingness can occur in $\bX_2$, in both $(\bX_2, \bX_3)$, and so on until $\bX_2$ to $\bX_5$ are unobserved.
We run an additional set of simulations where missingness can depend on the fully observed predictors and the outcome to evaluate how sensitive our results are to the missing at random assumption (in the deployment set). 
For single imputation, the outcome is not included in the imputation model and all predictors are imputed based on an iterative univariate linear regression model (i.e., \texttt{mice.impute.norm.predict} is used) with all remaining predictors included.
For multiple imputation, the outcome is included and Bayesian univariate linear regression models with uninformative priors (i.e., \texttt{mice.impute.norm}) are used for the imputation model. 
We use $m \in \{10, 20, 50\}$ imputations. 
In the simulations with a binary predictor, only the binary covariate is subject to missingness, and the missingness depends on the fully observed continuous covariate.
Single imputation is performed by imputing the most likely category (i.e., when the predicted probability exceeds 0.5, a $1$ is imputed, and a zero is imputed otherwise). Multiple imputation is performed using predictive mean matching (i.e., \texttt{mice.impute.pmm}), because the logistic regression imputation in \texttt{mice} essentially uses a weakly informative prior distribution.

We also distinguish three scenarios regarding the place of the missingness. 
Either the development set can be incomplete, or the deployment set can be incomplete, or both can be incomplete (in which case the missingness mechanism transfers between development and deployment set).
Both methods are evaluated by fitting the correctly specified outcome model on the potentially imputed development data, and using the (set of) models to predict the potentially imputed deployment cases. 
We evaluate both procedures in terms of the mean squared error (MSE) of the point prediction, the $95\%$ prediction interval coverage, and the prediction interval width. 
Finally, for multiple imputation, we distinguish between the results obtained through Rubin's rules and the mixture approach. 
All simulation conditions are repeated for 500 replications. All code required to reproduce the simulation results is available on \href{https://github.com/Fdvanleeuwen/Pred_interval}{GitHub}.

\section{Results} \label{sec:sims}

\subsection{Multivariate normal predictors}

\begin{figure}[h]
    \centering
    \includegraphics[width=0.8\linewidth]{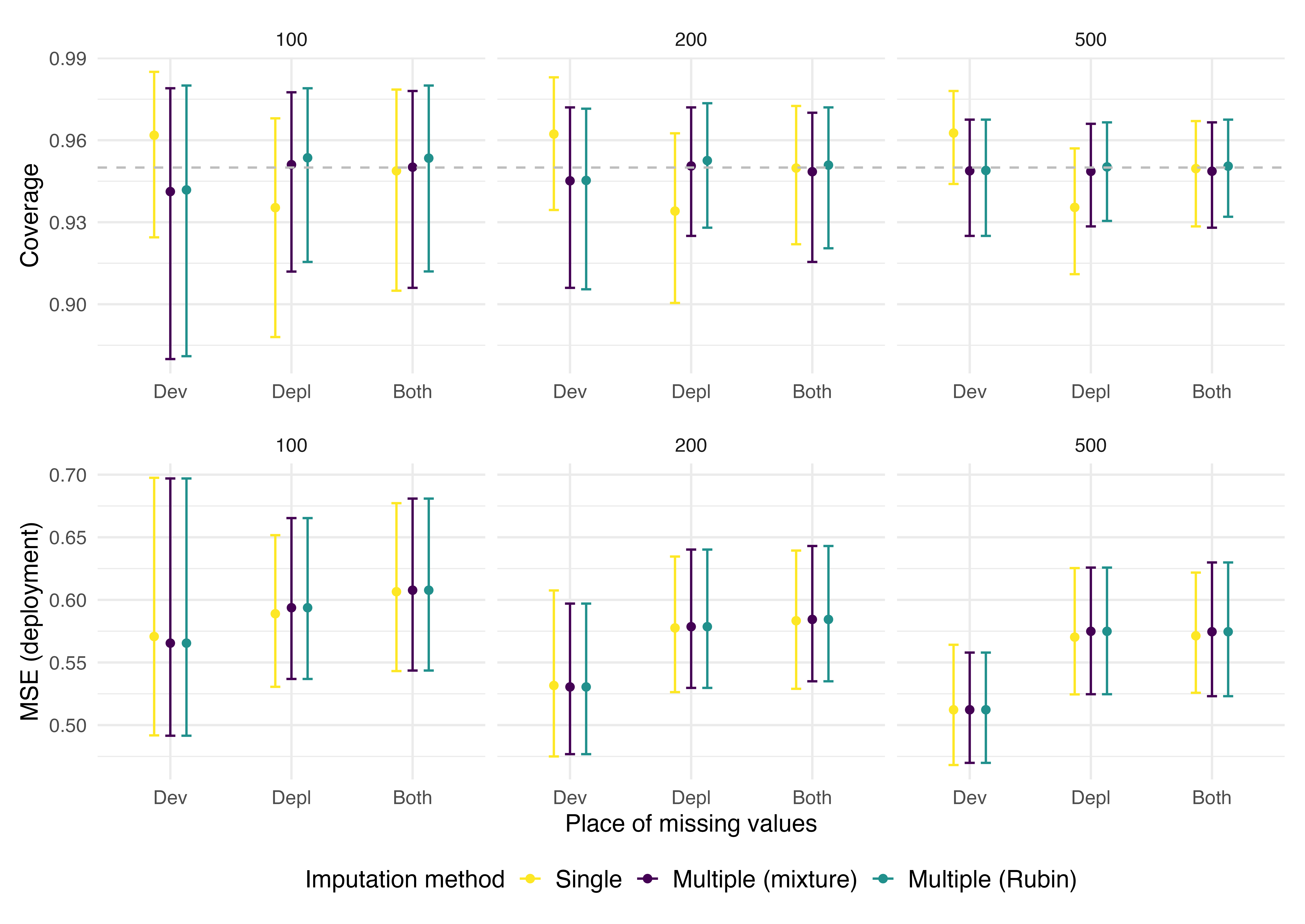}
    \caption{Marginal coverage (top) and mean squared error (bottom) in the simulation with continuous predictors for each location of the missing data and number of development samples, for single imputation and multiple imputation pooled as a mixture or with Rubin's rules; both poolings have the same point prediction. The correlations between predictors and the proportion of explained variance are set to 0.5, the missingness probability is set to 0.7 and the number of imputations is set to 20. Error bars show the 2.5\% and 97.5\% quantiles over the 500 replications.}
    \label{fig:marginal_coverage_mse}
\end{figure}

Our simulation results under the multivariate normal set-up show that, in terms of mean squared error, single and multiple imputation perform equivalently (Figure \ref{fig:marginal_coverage_mse}).  
Averaging over the imputations thus removes virtually all imputation noise from the point predictions.
However, in terms of prediction interval coverage, the results diverge. 
Marginally, single imputation produces acceptable results, especially when missing data occurs according to the same mechanism in both development and deployment data.
However, when the missing data occurs solely in the development data, or solely in the deployment data, over- and undercoverage occur, respectively. 
When the missing data occurs solely in the development data, uncertainty due to the missing data unaccounted for by single imputation inflates the estimated residual variance, yielding slight overcoverage when the deployment data are completely observed.
On the other hand, when the development data are completely observed, but the deployment data are not, the missing data uncertainty in the deployment data is not accounted for, yielding some undercoverage. 
These patterns become particularly severe when the correlation between the predictors is low and the proportion of explained variance in the outcome in the complete data is high, because the missing data then account for the largest share of the predictive uncertainty (see Figure \ref{fig:app_r2_vs_rho} in Appendix \ref{App:res_ap}).

Multiple imputation yields overall appropriately calibrated prediction intervals.
For the smallest sample sizes, finite sample errors result in slight undercoverage when only the development data are partially unobserved, and slight overcoverage when only the deployment data are partially unobserved (Figure \ref{fig:marginal_coverage_mse}).
However, these errors are within a $0.01$ point margin from the nominal coverage level, and are negligible from $N_\text{dev}=200$ onward. 
The coverage rates concentrate around the nominal values as the development sample size increases.  When all assumptions imposed by Rubin's rules are met, as is the case with normally distributed predictors, Rubin's rules and the mixture approach yield close to equivalent results in terms of prediction interval coverage and prediction interval width. 

\begin{figure}[t]
    \centering
    \includegraphics[width=0.8\linewidth]{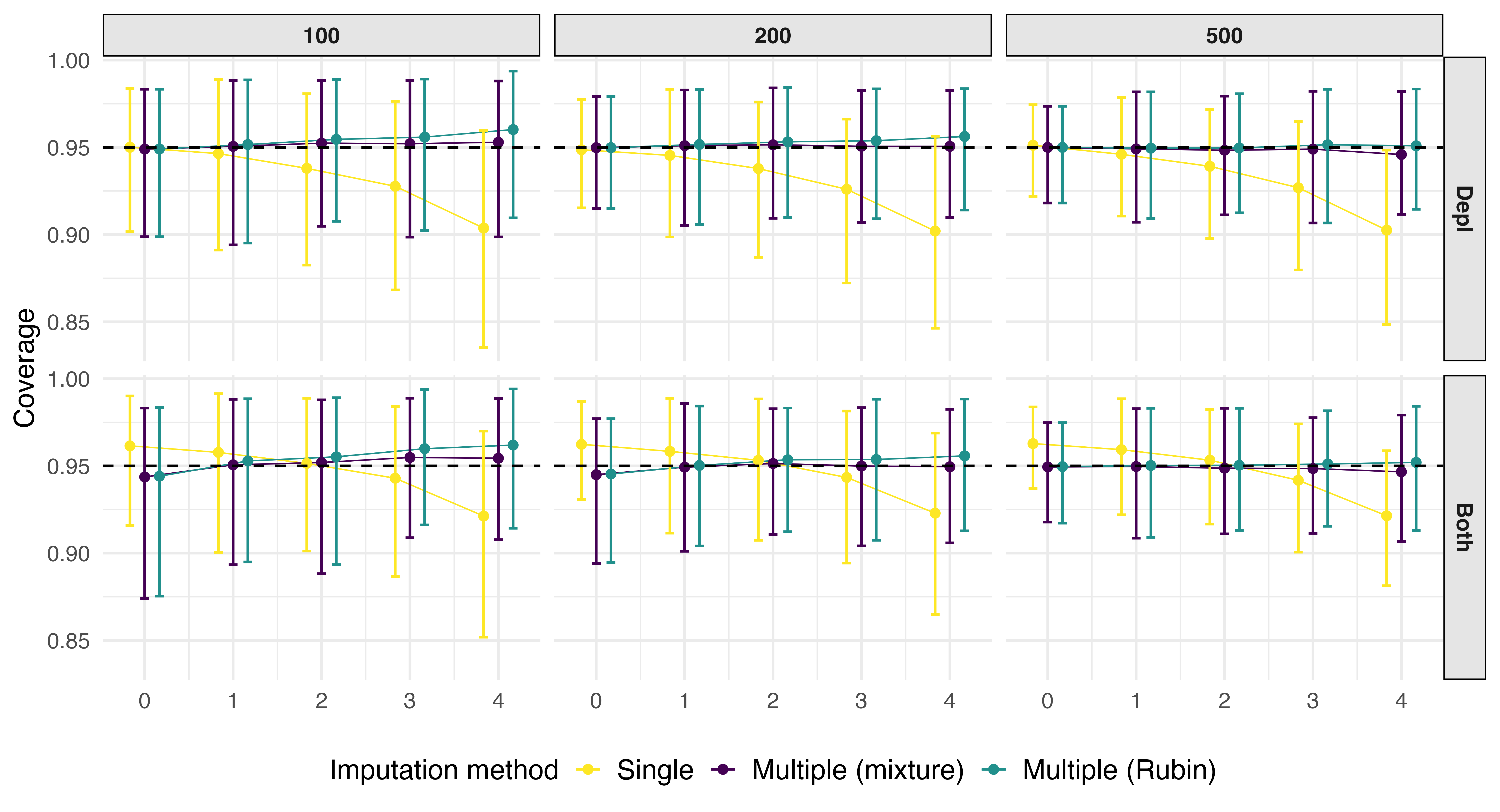}
    \caption{The conditional coverage in the simulation with continuous predictors per number of missing predictors in the deployment case and per number of development samples, for missingness only in the deployment data and in both the development and deployment data, for single imputation and multiple imputation pooled as a mixture or with Rubin's rules. The correlations between predictors and the proportion of explained variance are set to 0.5, the missingness probability is set to 0.7 and the number of imputations is set to 20. Error bars show the 2.5\% and 97.5\% quantiles over the 500 replications.}
    \label{fig:cov_cond}
\end{figure}

When looking at the coverage conditional on the missing data pattern, the problems with single imputation become more severe (Figure \ref{fig:cov_cond}).
When missing data occur only in the deployment set, coverage rates are valid for those records without missing data, but they quickly decrease in the presence of missing data, down to approximately $90\%$ for the cases with only a single observed predictor(For $R^2 = \rho = 0.5$). 
The problem becomes most severe when relatively little variance of the missing data can be explained (i.e., the correlation between predictors is low) and the proportion of explained variance of the outcome in the complete data is large, in which case the coverage rate can drop to about $0.7$.
When the missing data can be predicted with reasonable accuracy (i.e., when the correlation between predictors is large) and the proportion explained variance in the outcome is not too large, single imputation performs reasonably well, because there is relatively little information lost due to data being missing.
Moreover, the width of the single-imputation interval does not increase with the number of missing values. It even decreases slightly, because the imputed values vary less than the observed ones. 

\begin{figure}[t]
    \centering
    \includegraphics[width=0.8\linewidth]{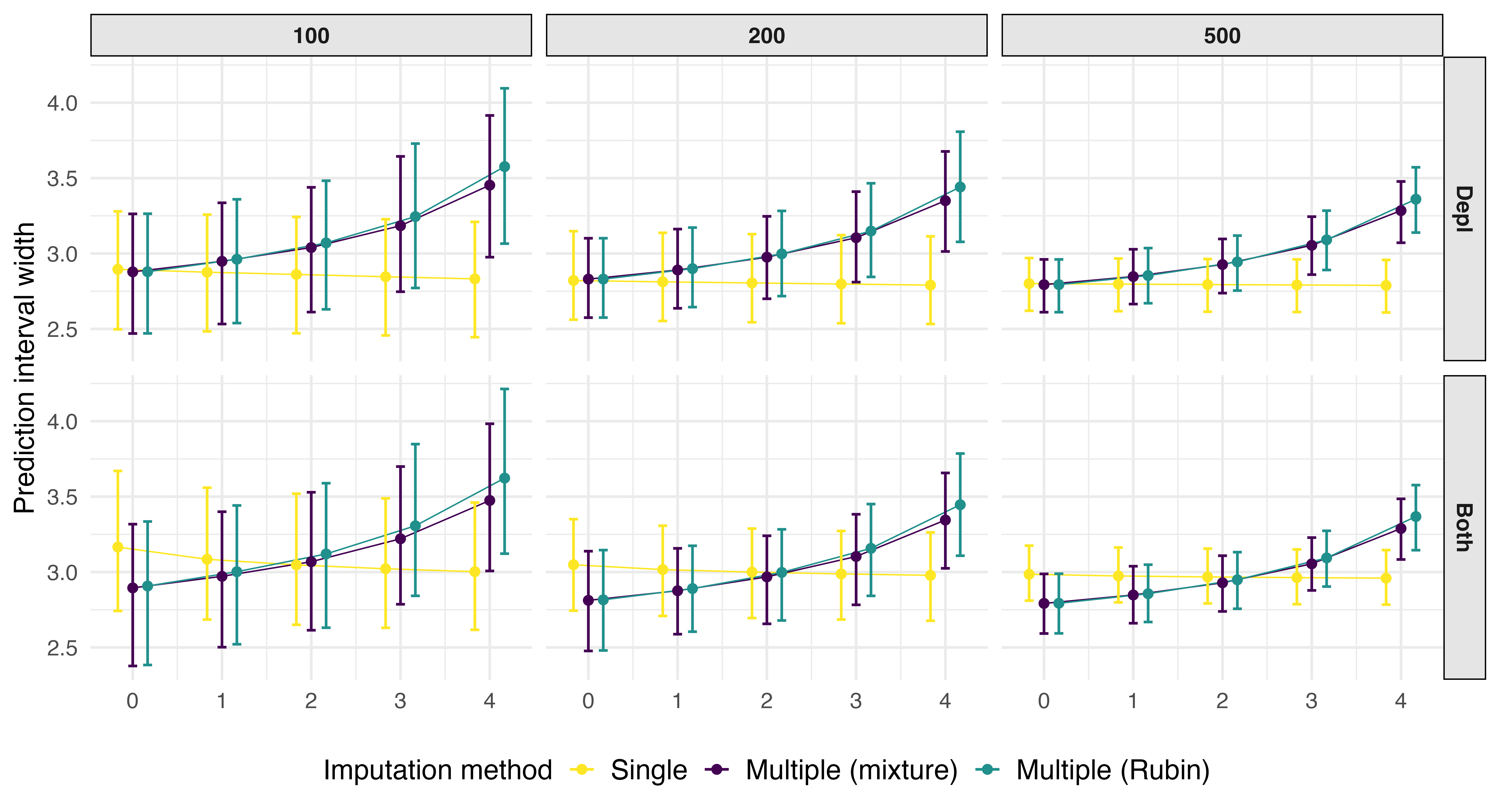}
    \caption{The prediction interval width in the simulation with continuous predictors per number of missing predictors in the deployment case and per number of development samples, for missingness only in the deployment data and in both the development and deployment data, for single imputation and multiple imputation pooled as a mixture or with Rubin's rules. The correlations between predictors and the proportion of explained variance are set to 0.5, the missingness probability is set to 0.7 and the number of imputations is set to 20. Error bars show the 2.5\% and 97.5\% quantiles over the 500 replications.}
    \label{fig:pi_width}
\end{figure}

Multiple imputation, on the other hand, yields close to nominal conditional coverage rates in all settings and for both Rubin's rules and the mixture approach, provided that the number of imputations is at least $m=20$ (Figure \ref{fig:cov_cond}).
Again, there is slight finite sample error for the smallest sample size (i.e., when $N_\text{dev} = 100$), but this disappears when the sample size is at least $N_\text{dev} = 200$.
Moreover, for the smallest number of imputations (i.e., $m=10$), there is also finite imputation error (Figure \ref{fig:app_numberimp} in Appendix \ref{App:res_ap}), especially when the between-imputation variance is large relative to the within-imputation variance (that is, when most of the predictors are missing, the proportion explained variance is large and the correlations between predictors are small).
When the number of imputations equals at least $m=20$, the problem essentially disappears.
While the coverage rates stay close to constant, the prediction interval width scales adequately with the number of missing values per record (Figure \ref{fig:pi_width}) and thus with the amount of missing information.
This pattern is consistent for all correlations between predictors and all values of the proportion of explained variance we consider (see also Figures \ref{fig:app_r2}, \ref{fig:app_rho}, \ref{fig:app_r2_vs_rho} in Appendix \ref{App:res_ap}).
We ran an additional simulation that confirmed the common finding in the prediction literature showing that with single imputation, the outcome $Y$ should be omitted from the imputation model, whereas for multiple imputation, the outcome should be included in the imputation model, and potentially marginalized over in the deployment data (Figure \ref{fig:app_cong} in Appendix \ref{App:res_ap}).
These findings extend to the prediction interval, in the sense that single imputation yields severe undercoverage marginally when the outcome is included in the imputation model, while multiple imputation yields overcoverage when the outcome is not included in the imputation model, although the degree of overcoverage is relatively modest.
Finally, we ran an additional simulation where the probability of missingness also depended on the outcome variable Y. This is still MAR in the development data, where Y is observed, but yields an MNAR setting in the deployment cases. The coverage rates in this setting were practically identical to those under missingness depending on X only, for both single and multiple imputation (Figure \ref{fig:app_MAR_X_Y} in Appendix \ref{App:res_ap}). A likely explanation is that the outcome is strongly related to the observed predictors, so that conditioning on these predictors captures most of the dependence of the missingness on $Y$.

\subsection{Binary predictor}

\begin{figure}[t]
    \centering
    \includegraphics[width=.8\linewidth]{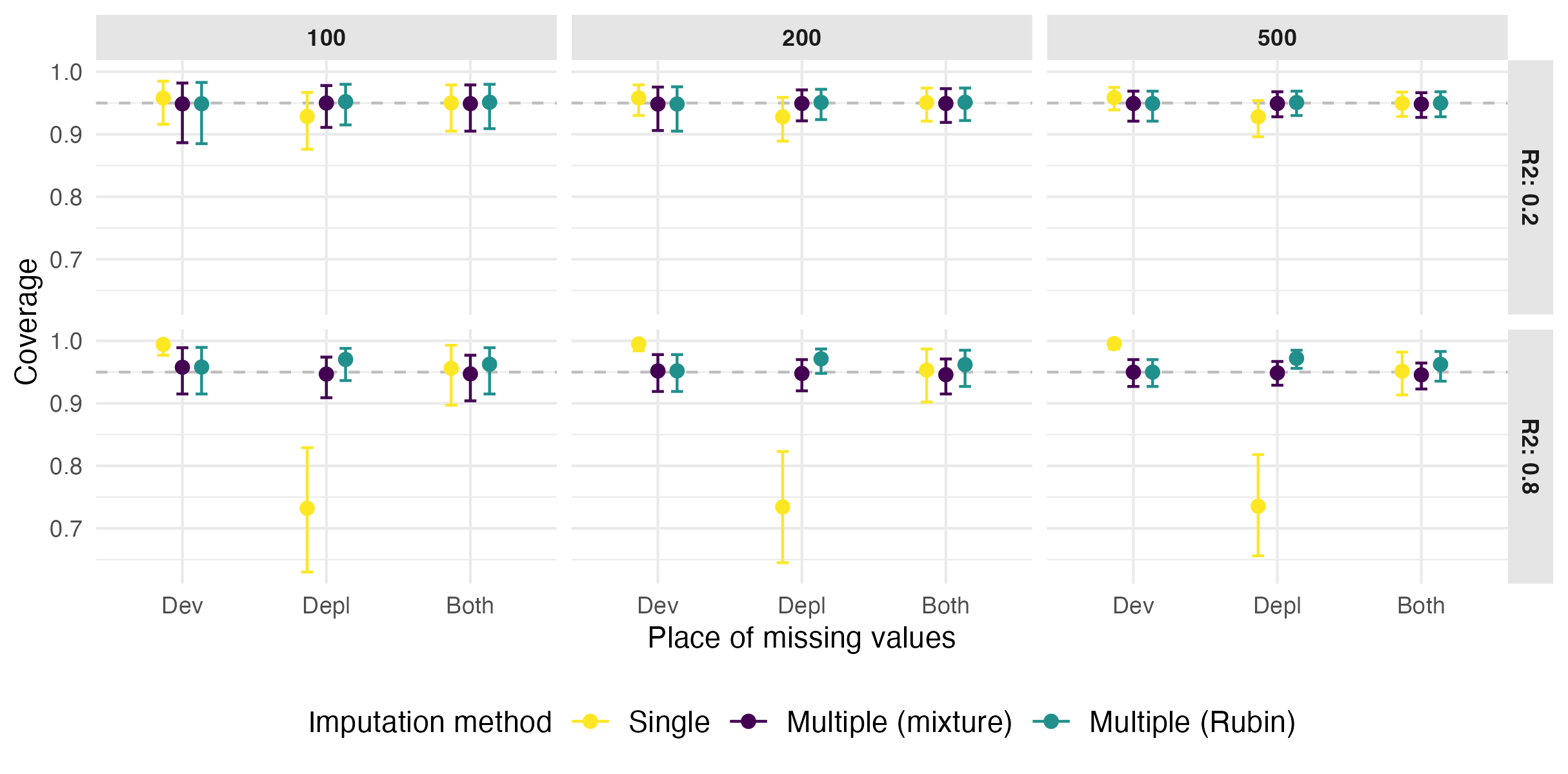}
    \caption{Prediction interval coverage in the simulation with a binary predictor for each sample size and location of the missing data, for a proportion of explained variance of 0.2 (top) and 0.8 (bottom), for single imputation (most likely class) and multiple imputation pooled as a mixture or with Rubin's rules. The missingness probability is set to 0.7 and the number of imputations to 20; results are averaged over the correlations between predictors. Error bars show the 2.5\% and 97.5\% quantiles over the replications.}
    \label{fig:bimodal}
\end{figure}

Our simulations with a binary predictor show overly conservative coverage rates and unnecessarily wide prediction intervals when pooling with Rubin's rules (Figure \ref{fig:bimodal}). 
This is especially the case when the binary predictor is strongly related to the outcome variable, and the outcome variable thus has a bimodal distribution after marginalizing over the missing data.
When the marginal outcome distribution remains close to normal, coverage is close to the nominal level (Figure \ref{fig:bin_r2} in Appendix \ref{App:res_ap}).
Rubin's rules also perform well when the deployment data are complete, because the between-imputation variance then stems only from the parameter estimates, which yield an approximately normal predictive distribution.
The mixture approach, on the other hand, yields nominal prediction interval coverage in all settings, regardless of marginal outcome distribution, as long as the distributional assumptions within the imputed data are met.
Finally, we remark that regardless of the simulation condition, the number of imputations has almost no effect on the coverage rates and essentially nominal coverage rates are obtained already with $m=20$ imputations (Figure \ref{fig:bin_m} in Appendix \ref{App:res_ap}). 
Single imputation again yields overcoverage marginally when missing data occurs solely in the development data, undercoverage when missing data occurs solely in the deployment data, and close to nominal coverage when the missingness mechanism is the same in the development and deployment data.
However, conditionally on whether X2 is observed, single imputation is miscalibrated (Figure \ref{fig:bin_condital} in Appendix \ref{App:res_ap}). When missing data occur only in the deployment data, coverage is nominal for completely observed cases but drops for cases with X2 missing. When missing data occur in both the development and deployment data, single imputation yields overcoverage for completely observed cases and undercoverage for cases with X2 missing. The prediction interval is thus right on average in that scenario, but invalid per pattern.
Note that using the predicted probability, instead of the most likely class, single imputation yields a lower MSE but still results in the same miscoverage (Figure \ref{fig:bin_prob_class}  in Appendix \ref{App:res_ap}).

\section{Empirical example}

We compare single imputation and multiple imputation on a prediction problem with real data. 
The goal is to predict forced expiratory volume (FEV) from four predictor variables: age, height, sex (female versus male), and smoking behavior (smoking versus non-smoking) using a linear regression model.
The data are obtained from the \texttt{Hmisc}-package \cite{Hmisc}.
Because the outcome variable is slightly skewed, we log-transform it before imputing and analyzing the data, and back-transform the predicted outcome and the lower and upper bounds of the prediction interval afterwards. 
The data are completely observed, but we introduce missing values in at most one predictor per case, with a MAR mechanism in which the probability of missingness depends on the other predictors. 
For multiple imputation, $m = 20$ imputations are drawn from normal linear regression models for continuous covariates and through predictive mean matching for categorical covariates. 
For single imputation, we predict using normal linear regression models or impute with the category with the highest predicted probability.
To evaluate the performance of both approaches, we perform 10-fold cross-validation, where we train the prediction and imputation models on all but the $k$th fold, and apply them to the $k$th fold.
Accordingly, we can evaluate the prediction performance and prediction interval coverage on multiple hold-out sets.
We average the results over $10$ draws of incomplete data.

\begin{figure}
    \centering
    \includegraphics[width=\linewidth]{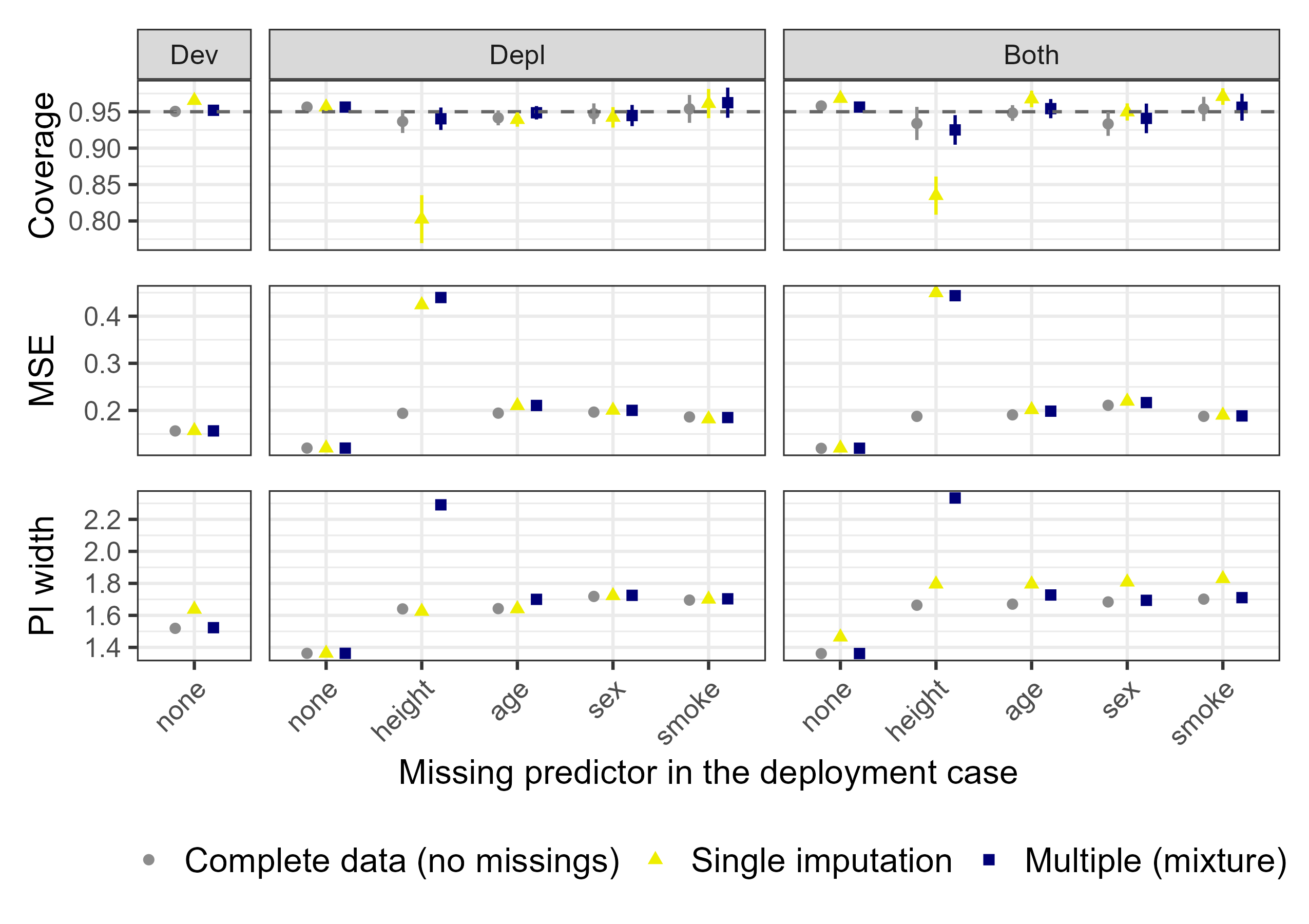}
    \caption{The coverage, mean squared error and prediction interval width for each missing predictor in the deployment case and each location of the missing data, for the model fitted on the complete data, single imputation and multiple imputation (mixture), where "none" refers to the completely observed rows in the deployment data.}
    \label{fig:empir}
\end{figure}

Figure \ref{fig:empir} shows that on these data, single and multiple imputation perform similarly in terms of prediction performance, but the patterns differ for coverage rates and the width of the prediction interval. 
Multiple imputation scales with the amount of missing data, yielding correct marginal coverage when missingness only occurs in the development data. 
When missing data occurs only in the deployment data, or in the development and deployment data, the prediction interval becomes wider mainly when important predictors such as height are missing, but less so when relatively unimportant predictors are missing. 
Coverage rates are approximately correct throughout.
For single imputation, slight overcoverage occurs when missing data occurs solely in the development data, because the residual variance is slightly inflated. 
When only deployment data are missing, or when both development and deployment data are missing, coverage rates are close to nominal for children without missing values and for children with age, sex, or smoking behavior missing, but substantially below nominal for those with height missing (about 0.80 and 0.84, respectively).
In short, both approaches yield similar point predictions, but only multiple imputation conveys that predictions for children with missing height are considerably less certain. An R implementation of this prediction model within the missing data workflow (Figure \ref{fig:workflow1}/\ref{fig:workflow2}) is given in Appendix \ref{App:E}.

\section{Discussion} \label{discussion}

Imputation is widely used to deal with missing data in prediction settings \cite{sisk_imputation_2023, le_morvan_whatsa_2021}.
Much of the literature on imputation for prediction has to date focused on the effect that different imputation strategies have on predictive accuracy, and showed that single imputation can safely be used to obtain accurate point predictions. 
In this paper, we show that if prediction uncertainty is of interest, single imputation is generally not reliable.
Uncertainty estimates that are provided by single imputation do not account for the uncertainty due to missing data. %(i.e., for the heteroskedasticity caused by missing data).
As a consequence, uncertainty estimates are biased marginally if the missingness mechanism is not exchangeable between development and deployment data. 
Conditionally on the missing data pattern, single imputation produces prediction intervals that  become too narrow when the amount of missing information increases.
If single imputation is used with the outcome included in the imputation model, uncertainty estimates are biased even further. 

Multiple imputation provides a principled way of dealing with missing data uncertainty in prediction contexts.
We showed that Rubin's rules are not generally applicable to pool predictions over multiple imputations, because they assume that the prediction error is approximately normally distributed.
This assumption fails when the predictors with missing data are not approximately normally distributed and have non-negligible coefficients.
Instead, we described a direct approach that targets the posterior predictive distribution as a mixture over the imputations, and showed how to obtain prediction intervals directly from the $m$ prediction models. 
Our simulations showed that multiple imputation yields close to nominal prediction interval coverage both marginally and conditionally on the missing data pattern for all sample sizes, and nominal coverage rates for sufficiently large sample sizes, provided that the number of imputations is not too small ($m=20$ provided reasonable results in our simulations).
That is, approximating the posterior predictive distribution marginalized over parameter and missing data uncertainty provides prediction intervals with good frequentist properties.
This approach automatically accounts for information lost due to missing data.
If missing data only occurs in the development data, the prediction interval widens due to increased parameter uncertainty. 
When the development data are completely observed, but the deployment data are not, the prediction varies over imputations in the deployment data, and the mixture takes this variation into account. 
When both development and deployment data are incompletely observed, both sources of missing data uncertainty are automatically accounted for. 

An important limitation of parametric prediction intervals, and thus also of mixtures of parametric prediction intervals, is that they provide valid coverage only if the model assumptions are met. 
That is, the outcome model must match the true conditional distribution of the outcome. 
Moreover, using imputations to account for missing data uncertainty further requires that the model for the missing data is approximately correct.
Our framework thus differs from assumption-lean procedures for quantifying prediction uncertainty, such as conformal prediction, which do not impose any assumption on the appropriateness of the prediction model. 
Such conformal procedures calibrate the prediction interval on hold-out data, such that nominal coverage can be guaranteed in expectation for unseen cases, under the assumption that the deployment cases are exchangeable with the development cases \cite{zaffran_conformal_2023}.
In the context of missing data, the exchangeability assumption extends to the missingness mechanism.
Under this assumption, coverage conditional on the missing data pattern can be guaranteed if there are sufficient data to calibrate the prediction interval for each missing data pattern. 
However, in practice, there is usually not enough data to calibrate each pattern separately, and further assumptions are required. 
For instance, missing completely at random suffices to guarantee conditional coverage \cite{zaffran_conformal_2023}.
Alternatively, valid conditional coverage can be obtained when the discrepancy between the distributions of the observed and imputed data can be estimated accurately \cite{fan_conformal_2026}.
If these assumptions are not met, nominal coverage conditional on the missing data pattern cannot be guaranteed.

Our approach requires stricter assumptions for the outcome model, but weaker assumptions on exchangeability. 
While the complete data are required to be exchangeable, the missing data mechanism is required to be ignorable in development and deployment data, but is not required to be exchangeable. 
In the context of medical research, such an exchangeability assumption on the missing data mechanism can be hard to satisfy. 
For instance, consider the case that some patients in the development data were too sick to take a particular set of measurements, but that we do have other indicators of disease status, such that the MAR assumption is feasible. 
For deployment cases, the measurement instrument might break down, yielding an MCAR mechanism for these cases. 
Such a situation poses no problem for multiple imputation, because the missingness mechanism is ignorable in both settings, while it does break the exchangeability assumption that conformal prediction requires.

At the same time, when the exchangeability assumption does hold, but the imputation or outcome model is flawed, multiple imputation might yield poor coverage.
These arguments should therefore not be read as a statement against conformal methods, but as a characterization of the settings in which model-based intervals offer a viable alternative.
Which set of assumptions is more feasible must be decided on a case-by-case basis.
What is more, there is nothing that prevents us from using prediction intervals based on multiple imputation in a conformal framework, where the mixture interval can be calibrated in an external hold-out set.
Conformal procedures that use an estimated conditional distribution yield marginally valid coverage in finite samples under exchangeability, whatever the quality of the model, and asymptotically valid coverage conditionally on the predictors when the conditional distribution is estimated consistently, also without exchangeability \cite{chernozhukov_distributional_2021}.
Calibrating the mixture distribution in this way might thus protect against either a misspecified model or a missingness mechanism that differs between calibration and deployment. 
Alternatively, when exchangeability can be assumed, it might still be interesting to explore whether multiple imputation can help to obtain more efficient prediction intervals, by accounting for missing data uncertainty before calibration.

We additionally remark that our procedure provides an approximate Bayesian solution.
In some circumstances, one might prefer the flexibility provided by a fully Bayesian procedure, in the sense that prior information can be incorporated.
In a fully Bayesian workflow, priors can be formulated on the imputation model parameters and the analysis model parameters \cite[]{erler_jointai_2021, erler_covariates_2016}.
However, such a joint modeling approach is typically computationally demanding and more restrictive in terms of the imputation models that can be used.
Alternatively, one might use a hybrid approach in which multiple imputation is combined with a Bayesian model for the outcome, which is completely supported by the \texttt{R}-package \texttt{brms} \cite{brms}.
Subsequently, samples from the posterior predictive distribution can be obtained for each imputed data set and mixed to obtain samples from the marginal posterior predictive distribution, which is akin to the approach described in this paper.
However, such an approach is computationally substantially more demanding. 
We stress that the quantiles of the prediction interval obtained with a standard multiple imputation approach can be obtained through a fast procedure that is readily available for use through the \texttt{predict\_mi()} function in the \texttt{R}-package \texttt{mice}. 
While the approach does not require sampling from the posterior predictive distribution, posterior samples can be obtained through a function argument. 

Finally, we remark that although we evaluated our approach for the normal linear model, the underlying arguments hold more generally. 
For any prediction model that yields a predictive distribution of the outcome given the completed data, the posterior predictive distribution is the average of these distributions over the imputations.
A $(1-\alpha) \cdot 100\%$ prediction interval can directly be obtained from the quantiles of this distribution, as described in Equation \ref{eq:cum-ppd} and Appendix \ref{App:C}.
Accordingly, every distributional regression method, such as quantile regression and tabular foundation models, can be used to obtain an (approximate) posterior predictive distribution that can be averaged over imputed data.
Two caveats apply. 
First, calibration of the resulting prediction intervals depends on the calibration of the component distributions. 
If these are miscalibrated, their average will also likely be miscalibrated. 
Second, the more flexible the prediction model, the harder it becomes to specify an imputation model that is congenial with it \cite{bartlett_multiple_2015}.
Evaluating the procedure for other model classes is another important direction for future research. 

\textbf{Recommendations.} In practice, when predictions for cases with missing predictor values should come with prediction intervals, we recommend the use of multiple imputation. 
When using multiple imputation, the outcome variable should be included in the imputation model, also when the outcome is not yet observed and is thus also imputed. 
Accordingly, the imputation model should be shipped together with the prediction model, such that deployment cases are imputed in the same way as the development cases.
Finally, the predictions should generally be pooled as a mixture rather than with Rubin's rules, and preferably at least 20 imputations are used. 
Pooling is available through the \texttt{predict\_mi()}-function in the \texttt{R}-package \texttt{mice}, but more work is needed on storing imputation models that can be used for imputing unseen cases.

\section*{Acknowledgments}
We gratefully acknowledge Gerko Vink and Hanne Oberman for stimulating comments and helpful discussions and Jonas Haslbeck for comments on an earlier version of the paper.

% optential journals
% Stats in medicine
% Statistical Methods in Medical Research
 
\newpage

%Bibliography
\bibliographystyle{unsrt}  
\bibliography{pred_int}  

\newpage

\appendix

\section{Ignorability of the missingness mechanism for prediction} \label{App:A}

We first summarize classical results on ignorability of the missing data for making inferences about the model parameters without prediction, as summarized by \cite{little_assumptions_2021}.
We distinguish between observed and missing components of the feature matrix $\bX = (\bX_\text{obs}, \bX_\text{mis})$ and let $\boldsymbol{R} = (r_{ij})$ denote the response indicator, with $r_{ij}=1$ if observation $i$ has variable $j$ recorded and $r_{ij}=0$ otherwise.
In continuation of the earlier text, we keep dropping the subscript for the unobserved deployment case (i.e., we use the notation $\br = \br_{n+1}, y = y_{n+1}$ and $\bx = \bx_{n+1}$ throughout).
For notational brevity, we collect all analysis model parameters in a single vector $\btheta = (\bbeta, \sigma^2)$. The covariate model parameters are denoted by $\bpsi$, and the parameters of the response mechanism are denoted $\bxi$. Inferences about the model parameters can then be based on the likelihood pertaining to the development data
\begin{equation}
p(\by, \bX, \boldsymbol{R} \mid \btheta, \bpsi, \bxi).
\end{equation}
Since the missing data $\bX_\text{mis}$ is unknown to us, it can be integrated out to obtain the full likelihood based on the observed data
\begin{align}
\int p(\by, \bX_\text{obs}, \bX_\text{mis}, \bR \mid \btheta, \bpsi, \bxi) d\bX_\text{mis} &= \int p(\by \mid \bX_\text{obs}, \bX_\text{mis}, \btheta) p(\bX_\text{obs}, \bX_\text{mis} \mid \bpsi) \\
& \qquad \times \quad p(\bR \mid \by, \bX_\text{obs}, \bX_\text{mis}, \bxi) d \bX_\text{mis}.
\end{align}
If the data are missing at random in the sense of \cite{rubin_inference_1976}, that is,
\begin{equation}
p(\bR \mid \by, \bX_\text{obs}, \bX_\text{mis}, \bxi) = p(\bR \mid \by, \bX_\text{obs}, \bxi),
\end{equation}
and the parameters of the missingness mechanism and the likelihood are distinct, the likelihood factors as
\begin{align}
\int p(\by, \bX_\text{obs}, \bX_\text{mis}, \bR \mid \btheta, \bpsi, \bxi) d\bX_\text{mis} &= \Bigg[\int p(\by \mid \bX_\text{obs}, \bX_\text{mis}, \btheta) p(\bX_\text{obs}, \bX_\text{mis} \mid \bpsi) d\bX_\text{mis} \Bigg] \\
& \qquad \times \quad p(\bR \mid \by, \bX_\text{obs}, \bxi),
\end{align}
where the latter term is independent of the parameters for the data models $\btheta$ and $\bpsi$. Hence, inferences can be based on what is sometimes called the "ignorable likelihood"
\begin{equation}
p(\by, \bX_\text{obs} \mid \btheta, \bpsi) = \int p(\by \mid \bX_\text{obs}, \bX_\text{mis}, \btheta) p(\bX_\text{obs}, \bX_\text{mis} \mid \bpsi) d\bX_\text{mis}.
\end{equation}
Accordingly, if the parameters of the data model and the parameters of the missingness mechanism are a priori independent (i.e., $p(\btheta, \bpsi, \bxi) = p(\btheta) p(\bpsi)p(\bxi)$), the posterior distribution of the data model parameters is obtained by integrating out the missing data
\begin{align}
p(\btheta, \bpsi \mid \by, \bX_\text{obs}) &= \int p(\bX_\text{mis}, \btheta, \bpsi \mid \by, \bX_\text{obs}) d\bX_\text{mis} \\
& \propto p(\btheta) p(\bpsi) \int p(\by \mid \bX_\text{obs}, \bX_\text{mis}, \btheta) p(\bX_\text{obs}, \bX_\text{mis} \mid \psi) d\bX_\text{mis}.
\end{align}
Moreover, if one is solely interested in the regression model parameters $\btheta$, its posterior distribution can be obtained by marginalizing over $\bpsi$
\begin{equation}
p(\btheta \mid \by, \bX_\text{obs}) = \int p(\btheta, \bpsi \mid \by, \bX_\text{obs}) d\bpsi.
\end{equation}

If there is no missing data in development or deployment data, the posterior predictive distribution is given by
\begin{equation}
    p(y \mid \bx, \bX, \by) = \int p(y \mid \bx, \btheta) p(\btheta \mid \bX, \by) d\btheta.
\end{equation}
Alternatively, consider the case that the development data are incomplete, but the deployment data are completely observed except for the outcome $y$ (as can be expected for new cases). Additionally, assume that the deployment data are not used to estimate the parameters of the imputation model. This is common practice in a deployment setting. Moreover, it typically results in relatively little lost information in terms of predictions, because the parameters of the prediction model are only affected indirectly. 
That is, the deployment case may contribute to slightly better imputations because it can be used to update the imputation model parameters, but it bears no direct information about the prediction model parameters, because the outcome is not observed. 
In this setting, we can plug in the posterior distribution integrated over the missing development data into the posterior predictive distribution, which yields
\begin{align}
p(y \mid \bx, \bX_\text{obs}, \by) &= \iiint p(y, \bX_\text{mis}, \bpsi, \btheta \mid \bx, \bX_\text{obs}, \by) d\bX_\text{mis} d\bpsi d\btheta \\
&= \int p(y \mid \bx, \btheta) p(\btheta \mid \by, \bX_\text{obs}) d\btheta,
\end{align}
where marginalization over $\bpsi$ and $\bX_\text{mis}$ is implicit in the posterior distribution of $\btheta$. 
Since ignorability ensures that the missing data can be ignored when estimating the posterior distribution of the parameters, the classical notion of ignorability extends to the posterior predictive distribution.

However, if the deployment cases are incompletely observed, we require a model for the missingness in $\bx$, too, indexed by a set of parameters $\bomega$, which may or may not be equal to the set of parameters for the development data missingness. The distribution of $y$ given the observed information $\bx_{\text{obs}}$ and $\br$ can be written as
\begin{equation}
p(y \mid \br, \bx_\text{obs}, \btheta, \bpsi, \bomega) = \frac{
\int p(y, \bx_\text{obs}, \bx_\text{mis} \mid \btheta, \bpsi) 
p(\br \mid y, \bx_\text{obs}, \bx_\text{mis}, \bomega) d \bx_\text{mis}
}{
\iint p(y, \bx_\text{obs}, \bx_\text{mis} \mid \btheta, \bpsi) 
p(\br \mid y, \bx_\text{obs}, \bx_\text{mis}, \bomega) d \bx_\text{mis} d y
}.
\end{equation}
To achieve ignorability, it suffices that 
\begin{equation}
p(\br \mid y, \bx_\text{obs}, \bx_\text{mis}, \bomega) = p(\br \mid \bx_\text{obs}, \bomega),
\end{equation}
in which case the model for the missingness mechanism leaves the integral and thus cancels. Additionally, the model for the observed covariates can be taken out of the integrals and thus cancels. Hence, the conditional distribution of $y$ no longer depends on the response indicator
\begin{align}
p(y \mid \br, \bx_\text{obs}, \btheta, \bpsi, \bomega) &= \frac{
\int p(y, \bx_\text{mis} \mid \bx_\text{obs}, \btheta, \bpsi) d\bx_\text{mis}
}{
\iint p(y, \bx_\text{mis} \mid \bx_\text{obs}, \btheta, \bpsi) d\bx_\text{mis} dy
} \\
&= \int p(y \mid \bx_\text{obs}, \bx_\text{mis}, \btheta) p(\bx_\text{mis} \mid \bx_\text{obs}, \bpsi) d \bx_\text{mis},
\end{align}
which shows that the conditional distribution of $y$ given the observed data depends on the model for the missing covariates, but not on the model for the missingness mechanism, making the missingness mechanism ignorable.
Finally, the posterior predictive distribution of $y$ given the observed data is obtained by integrating out the model parameters, yielding
\begin{equation} \label{eq:ppd-explicit}
p(y \mid \br, \bx_\text{obs}, \bX_\text{obs}, \by) 
= \iiint p(y \mid \bx_\text{obs}, \bx_\text{mis}, \btheta) p(\bx_\text{mis} \mid \bx_\text{obs}, \bpsi) p(\btheta, \bpsi \mid \by, \bX_\text{obs}) d\bpsi d\btheta d\bx_\text{mis},
\end{equation}
where again integration over $\bX_\text{mis}$ is implicit in the posterior distribution of the parameters, and dependence on $\br$ and $\bR$ are dropped per the ignorability assumption.

To connect Equation \ref{eq:ppd-explicit} to Equation \ref{eq:ppd-obs}, note that the posterior given the observed data equals the posterior given the completed data, averaged over the missing development data
\begin{equation}
p(\btheta, \bpsi \mid \by, \bX_\text{obs}) = \int p(\btheta, \bpsi \mid \by, \bX) p(\bX_\text{mis} \mid \bX_\text{obs}, \by) d\bX_\text{mis}.
\end{equation}
Moreover, with a priori independent parameters, the posterior factors as $p(\btheta, \bpsi \mid \by, \bX) = p(\btheta \mid \by, \bX) p(\bpsi \mid \bX)$. Substituting both into Equation \ref{eq:ppd-explicit} yields
\begin{align}
p(y \mid \bx_\text{obs}, \bX_\text{obs}, \by) 
&= \iint \left(\int p(y \mid \bx, \btheta) p(\btheta \mid \by, \bX) d\btheta
\right) \left( \int p(\bx_\text{mis} \mid \bx_\text{obs}, \bpsi) p(\bpsi \mid \bX) d\bpsi \right) \nonumber \\
&\qquad \times  p(\bX_\text{mis} \mid \bX_\text{obs}, \by) d\bx_\text{mis} d\bX_\text{mis} \nonumber \\
&= \iint p(y \mid \bx, \bX, \by)\, p(\bx_\text{mis} \mid \bx_\text{obs}, \bX, \by)\,
   p(\bX_\text{mis} \mid \bX_\text{obs}, \by)\, d\bx_\text{mis}\, d\bX_\text{mis},
\end{align}
which is Equation \ref{eq:ppd-obs}. The first factor is the complete-data posterior predictive distribution of Equation \ref{eq:ppd}, evaluated at the completed data and the remaining factors are the distributions of the missing deployment and development data which are approximated by the multiple imputations. 

\section{Rubin's rules for predictions under the normal linear regression model} \label{App:B}

Rubin's rules \cite{rubin1987} are concerned with inference about a parameter.
Here, we stretch these results by applying them to the unobserved outcome $y$, and identify the assumptions that might be violated in a prediction context. 
Throughout, we denote the imputed predictor data $\tilde \bX = (\bX_\text{obs}, \tilde \bX_\text{mis})$, and denote the imputed predictor for the deployment case analogously.
To keep the exposition concise, we adopt the noninformative prior distributions of \cite[Section 3.3]{rubin1987} for the parameters of interest without further discussion.

First, Rubin assumes that with complete data, inferences can be based on a normal approximation to the posterior distribution.
Applied to our setting, this implies that 
\begin{equation}
    (\hat y - y) \sim \mathcal{N}(0, U),
\end{equation}
where $\hat y = \bx^T \hat \bbeta$ denotes the prediction that would have been obtained without missing data, and $U = \hat \sigma^2(1 + \bx^T (\bX^T \bX)^{-1} \bx)$ denotes the variance of the prediction error.
Because $\sigma^2$ is estimated, the exact distribution is $t_{n-p-1}$, which is close to normal unless $n-p$ is small. 

Second, Rubin assumes that the imputations are $m$ independent draws from the posterior predictive distribution of the missing data $p(\bx_\text{mis}, \bX_\text{mis} \mid \bx_\text{obs}, \bX_\text{obs}, \by)$.
Averaging the completed-data predictive distributions over these draws gives the mixture in Equation \ref{eq:mixture}, which converges to the posterior predictive distribution as $m \to \infty$. 
Using these draws, the following quantities can be defined:
\begin{align}
\hat y_\text{MI} &= \frac{1}{m} \sum_{j=1}^m \hat y_{(j)} = \frac{1}{m} \sum_{j=1}^m \tilde \bx_{(j)}^T \hat \bbeta_{(j)}, \\
U_\text{MI} &= \frac{1}{m} \sum_{j=1}^m U_{(j)} =  \frac{1}{m} \sum_{j=1}^m \hat \sigma^2_{(j)}(1 + \tilde \bx^T_{(j)}(\tilde \bX^T_{(j)} \tilde \bX_{(j)})^{-1}\tilde \bx_{(j)}), \\
B_\text{MI} &= \frac{1}{m-1} \sum_{j=1}^m (\hat y_{(j)} - \hat y_\text{MI})^2,
\end{align}
where $\hat y_\text{MI}$ and $U_\text{MI}$ denote the prediction and the within-imputation variance averaged over the imputations, and $B_\text{MI}$ denotes the between-imputation variance of the predictions. 
Throughout, we use $\hat y_\infty$, $U_\infty$ and $B_\infty$ to denote the limiting values of these quantities as the number of imputations tends to infinity.

Third, Rubin's assumptions impose that, over the missing data, the complete-data prediction $\hat y$ is normally distributed around $\hat y_\infty$:
\begin{equation}
    (\hat y_\infty - \hat y) \sim \mathcal{N}(0, B_\infty).
\end{equation}
Because the imputations are drawn from the posterior predictive distribution of the missing data, each $\hat y_\infty - \hat y_{(j)}$ is an independent draw from this distribution, and therefore
\begin{equation}
    (\hat y_\infty - \hat y_\text{MI}) \sim \mathcal{N}(0, B_\infty/m).
\end{equation}

Fourth, Rubin assumes that the within-imputation variance is essentially constant across imputations, such that $U_\text{MI} \approx U_\infty \approx U$.
This is reasonable given that $U_{(j)}$ is dominated by the residual variance $\hat \sigma^2_{(j)}$, which is estimated from all development cases.
The prediction error with $m$ imputations can then be decomposed as
\begin{equation}
    \hat y_\text{MI} - y = (\hat y_\text{MI} - \hat y_\infty) + (\hat y_\infty - \hat y) + (\hat y - y).
\end{equation}
These terms are approximately independent, because the imputations are drawn independently of $\hat y$ and $y$, and $U$ is approximately constant.
Hence, if all assumptions hold and the within- and between-imputation variances are known,
\begin{equation}
    (\hat y_\text{MI} - y) \sim \mathcal{N}(0, U_\infty + (1 + \frac{1}{m}) B_\infty).
\end{equation}
Under the assumptions stated above, $B_\text{MI}$, estimated from $m$ imputations, follows a scaled $\chi^2_{m-1}$ distribution.
Accordingly, the prediction error $(\hat y_\text{MI} - y)$ given $m$ imputations follows a Behrens-Fisher distribution, which can be well approximated by a $t_\nu$-distribution with squared scale $U_\text{MI} + (1+1/m)B_\text{MI}$ on $\nu$ degrees of freedom \cite[see][for the expression for the degrees of freedom]{barnard_df_1999}.

The main issue with Rubin's rules applied to a prediction context is the distribution of $(\hat y_\infty - \hat y)$.
If the deployment case is completely observed, $\hat y = \bx^T \hat \bbeta$ varies over the missing data only through $\hat \bbeta$.
This distribution is then asymptotically normal and $B_\infty$ vanishes as the sample size increases.
If the deployment case has missing covariates, however, $\hat y$ also depends on the unobserved $\bx_\text{mis}$, and for large $n$
\begin{equation}
\hat y - \hat y_\infty \approx \bbeta_\text{mis}^T\{\bx_\text{mis} - E(\bx_\text{mis} \mid \bx_\text{obs})\},
\end{equation}
where $\bbeta_\text{mis}$ contains the coefficients of the missing covariates. 
This term follows the distribution of $\bbeta_\text{mis}^T \bx_\text{mis}$ given $\bx_\text{obs}$, which is neither normal nor asymptotically normal in general, and its variance $B_\infty$ does not vanish with $n$.
Note that $(\hat y_\text{MI} - \hat y_\infty)$ and $(\hat y - y)$ are (approximately) normal by the central limit theorem (as $m$ increases) and by our modeling assumptions, respectively.
Hence, $\hat y_\text{MI} - y$ is approximately normal only if $\bbeta_\text{mis}^T\bx_\text{mis}$ given $\bx_\text{obs}$ is approximately normal, or if $B_\infty$ is small relative to $U_\infty$.
In the latter case, the non-normal term is dominated by the complete-data prediction error $(\hat y - y)$.
However, both the shape of $\bbeta_\text{mis}^T \bx_\text{mis} \mid \bx_\text{obs}$ and the ratio $B_\infty/U_\infty$ are essentially independent of the sample size and the number of imputations.
There is thus no straightforward solution other than modeling the posterior predictive distribution explicitly, using the mixture in Equation \ref{eq:mixture}.

\section{Approximating the quantiles of the posterior predictive distribution} \label{App:C}

Following Equation \ref{eq:ppd-obs}, the posterior predictive distribution is defined as the distribution of the unobserved outcome given the complete (i.e., observed and missing) data, averaged over the missing data.
As stated previously, when samples from the posterior predictive distribution are available, every functional of it (e.g., its mean, variance, or quantiles) can be approximated using these samples, which can be extremely convenient.
However, when the goal is to obtain a prediction interval, these samples may not be required, because the only requirement is to obtain the quantiles that define an equal-tailed $(1-\alpha) \cdot 100\%$ prediction interval.
These quantiles can be obtained from the cumulative posterior predictive distribution. 
This cumulative distribution is defined as
\begin{align}
F_y(T \mid \bx_\text{obs}, \bX_\text{obs}, \by) &= \int_{-\infty}^T p(y \mid \bx_\text{obs}, \bX_\text{obs}, \by) dy \\
&= \Pr(y \leq T \mid \bx_\text{obs}, \bX_\text{obs}, \by) \\
&= \lim_{m\to \infty} \frac{1}{m} \sum_{j=1}^m \Pr(y \leq T \mid \tilde \bx_{(j)}, \tilde \bX_{(j)}, \by).
\end{align}
Applied to our setting, this yields a mixture of $t$-distributions as defined in Equation \ref{eq:mixture}, but we note that the procedure is more general, as we illustrate in Appendix \ref{App:D}.
Obtaining the relevant quantiles requires access to the inverse cumulative posterior predictive distribution, which typically has no closed-form solution. 
Nevertheless, the cumulative distribution function is monotonic non-decreasing and each quantile of the mixture distribution is bounded from below and above by the respective minimum and maximum of the corresponding quantiles in each component of the mixture distribution.
A simple bisection algorithm can be used to obtain the quantiles of the mixture distribution. 
We describe the procedure in Algorithm \ref{alg:bisection}.

\begin{algorithm}[ht]
\caption{Bisection for the quantiles of the mixture posterior predictive distribution}
\label{alg:bisection}
\begin{algorithmic}[1]
\Require Imputation-specific predictions $\hat y_{(j)} = \tilde \bx_{(j)}^T \hat \bbeta_{(j)}$ and scales $\hat s_{(j)}$, $j = 1, \dots, m$; degrees of freedom $\nu = n - p - 1$; probability level $\tau \in (0,1)$; number of iterations $K$.
\Ensure Approximate $\tau$-quantile $\hat T_\tau$ of the posterior predictive distribution.
\State $T_\text{lower} \gets \min_j \big\{\hat y_{(j)} + \hat s_{(j)} F_\nu^{-1}(\tau)\big\}$ \Comment{smallest component quantile}
\State $T_\text{upper} \gets \max_j \big\{\hat y_{(j)} + \hat s_{(j)} F_\nu^{-1}(\tau)\big\}$ \Comment{largest component quantile}
\For{$k = 1, \dots, K$}
    \State $T_\text{mid} \gets (T_\text{lower} + T_\text{upper})/2$
    \State $G(T_\text{mid}) \gets \frac{1}{m} \sum_{j=1}^m F_\nu\big((T_\text{mid} - \hat y_{(j)}) / \hat s_{(j)}\big)$ \Comment{mixture CDF at midpoint}
    \If{$G(T_\text{mid}) > \tau$}
        \State $T_\text{upper} \gets T_\text{mid}$ \Comment{quantile lies below $T_\text{mid}$}
    \Else
        \State $T_\text{lower} \gets T_\text{mid}$ \Comment{quantile lies at or above $T_\text{mid}$}
    \EndIf
\EndFor
\State \Return $\hat T_\tau \gets (T_\text{lower} + T_\text{upper})/2$
\end{algorithmic}
\end{algorithm}

The convergence error (i.e., the absolute difference between the returned value and the exact quantile of the $m$-component mixture) of the bisection algorithm is at most $(T_\text{upper}^{(0)} - T^{(0)}_\text{lower})/2^{K+1}$, where $T^{(0)}_\text{lower}$ and $T^{(0)}_\text{upper}$ denote the minimum and maximum quantiles across imputed data sets for each deployment case. 
Hence, a modest number of iterations for the bisection algorithm typically suffices.
We used $K=20$ throughout.
Moreover, the algorithm can be vectorized over deployment cases, and hence the computational cost of the algorithm is negligible compared to the runtime of the imputation procedure.
To construct a $95\%$ prediction interval for $1000$ deployment observations, $m = 50$ imputations and $K = 20$, the median runtime of the algorithm over $100$ repetitions is approximately $413$ milliseconds on a standard laptop.
The algorithm is implemented in the \texttt{predict\_mi}-function in the \texttt{R}-package \texttt{mice} \cite{mice}.

\section{A quantile regression-based 95\% prediction interval}\label{App:D}

In this section, we briefly illustrate the construction of a $95\%$ prediction interval that is obtained via quantile regression instead of linear regression.
For simplicity, we assume the data set is large enough that we can ignore parameter uncertainty, and hence the only complicating factor is missing data uncertainty.
We generate $2000$ development cases from a $5$-variate normal distribution with common variance $\sigma_{X_j}^2=1$ and common covariance $\sigma_{X_jX_{j'}} = 0.5$.
Subsequently, we remove $40\%$ of the values from the predictor matrix according to an MCAR mechanism.
The regression coefficients are defined as $\bbeta = [0, 0.25, 0.5, 0.75, 1]$ and the residual variance of the outcome equals $\sigma^2 = 1$. 
We also generate $20000$ deployment cases according to the same mechanism and the goal is to predict the outcome for these unobserved records using a quantile regression method, as well as to create a $95\%$ prediction interval with nominal coverage for each missing data pattern.
We impute the data $m=50$ times with the default \texttt{mice} settings for MI and with \textit{norm.predict} for SI. The experiment is repeated 20 times. 
 
\begin{figure}[H]
    \centering
    \includegraphics[width=1\linewidth]{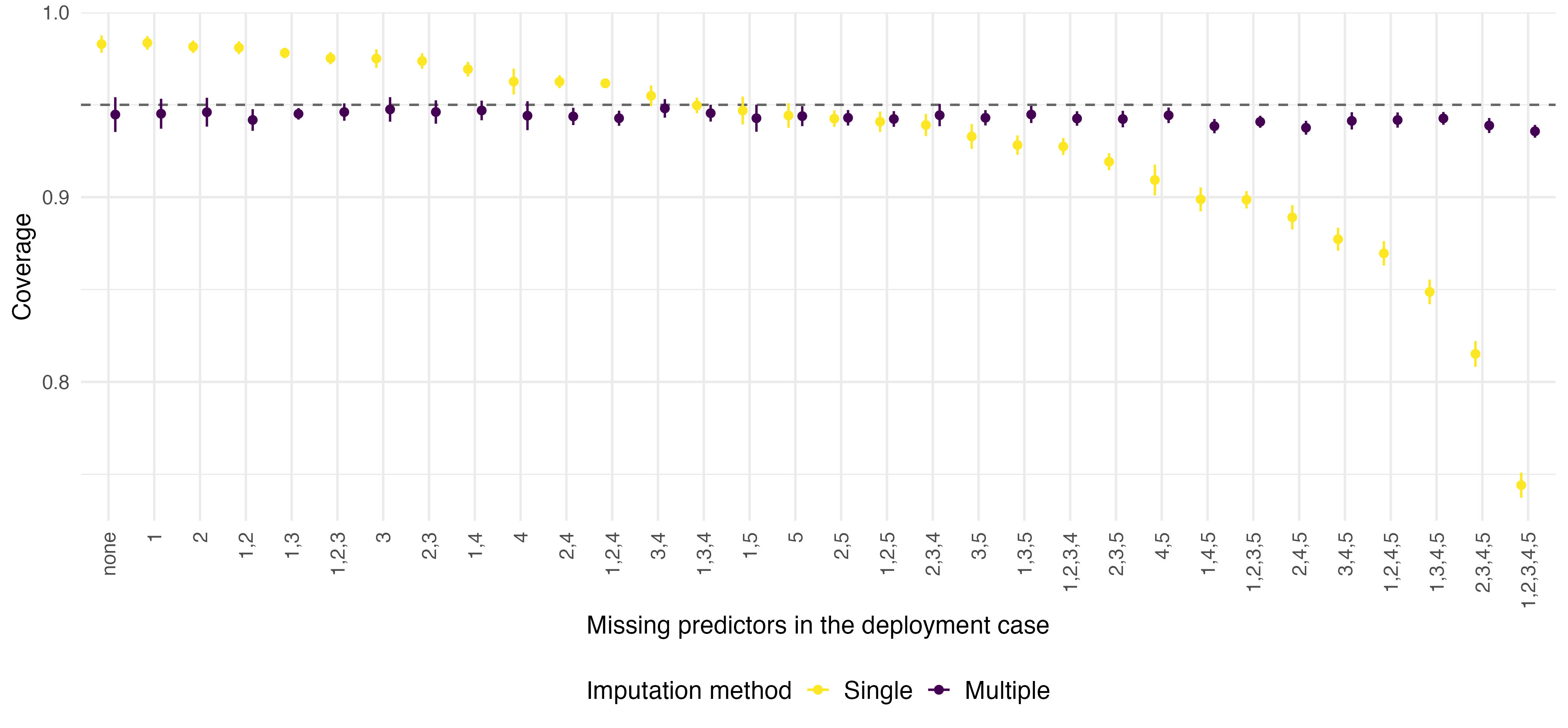}
    \caption{The conditional coverage of the quantile regression prediction interval for single imputation (without the outcome in the imputation model) and multiple imputation ($m = 50$, with the outcome) per set of missing predictors in the deployment case: no missing predictors first, then ranked by the coverage of single imputation. Points are the mean over 20 replications; error bars show the 95\% confidence interval of the mean.}
    \label{fig:quant_reg}
\end{figure}

To generate the prediction interval, we predict $L=500$ equally spaced quantile levels $\tau_\ell \in [10^{-6}, 1 - 10^{-6}]$. 
For each deployment case, the predicted quantiles for each imputed data set $(j)$, $\hat Q_{(j)}(\tau_\ell \mid \tilde \bx_{(j)})$ yield an estimate of the conditional cumulative distribution function
\begin{equation}
\hat F_{(j)}(T \mid \tilde \bx_{(j)}) = \frac{1}{L} \sum_{\ell=1}^L \mathbb{1} \big\{\hat Q_{(j)}(\tau_\ell \mid \tilde \bx_{(j)}) \leq T\big\},
\end{equation}
which is non-decreasing in $T$.
The posterior predictive distribution is then approximated by the mixture $\frac{1}{m}\sum_{j=1}^m \hat F_{(j)}(T \mid \tilde \bx_{(j)})$, and its $0.025$ and $0.975$ quantiles are obtained with Algorithm \ref{alg:bisection}, where the component quantiles $\hat Q_{(j)}(\tau \mid \tilde \bx_{(j)})$ serve as initial bounds.
The empirical coverage of the $95\%$ prediction intervals over all deployment cases equals $94.3\%$ for MI and $93.0\%$ for SI.
Coverage per missing data pattern ranges from $93.6\%$ to $94.8\%$ for MI (Figure \ref{fig:quant_reg}), which is slightly anticonservative, due to ignoring parameter uncertainty in the development samples. 
For single imputation, coverage ranges between $74.4\%$ and $98.4\%$.
These results include deployment cases with all covariates missing, for which the prediction interval reduces to an interval based on the marginal distribution of the outcome.
We emphasize that the current illustration provides nothing more than a proof of concept. 
Future theoretical work and simulations might report on the prediction interval validity in more realistic settings (i.e., when parameter uncertainty is substantial and sample sizes are small). 

\section{Applied example pooling predictions}
\label{App:E}
The following example shows how to implement the workflow depicted in Figures \ref{fig:workflow1}/\ref{fig:workflow2} with \textit{mice}. Similar to the empirical example, a linear regression model is fitted with the following form:

\begin{equation}
    Y_{ \log(FEV)} = \beta_0 + \beta_1 X_{age} +
    \beta_2 X_{height} + \beta_3 X_{sex} + \beta_4 X_{smoking} + \epsilon
\end{equation}

Three scenarios based on where the missing values occur are shown:

\begin{itemize}
    \item Missing values in development and deployment
    \item Missing values only in development
    \item Missing values only in deployment
\end{itemize}

\begin{lstlisting}[language=R]
# load dependencies
library(mice)
library(ggmice)

# For reproducibility
set.seed(123)  

# Load data set and remove if column
Hmisc::getHdata(FEV)
df_full <- subset(FEV, select = -id)

# Check outcome distribution
hist(df_full$fev, breaks = 20, main = "Distribution of forced expiratory volume (FEV)")

# we take the log
df_full <- df_full %>% 
  mutate(fev = log(fev))

hist(df_full$fev, breaks = 20, main = "Distribution of log forced expiratory volume (FEV)")

# Split data into development and deployment sets
data_dev <- df_full[1:500, ]
data_depl <- df_full[501:654, ]

# Create missing data patterns (MCAR in predictors only)
n_features <- ncol(data_dev) - 1
missing_pattern <- (1 - upper.tri(diag(n_features + 1)))[2:(n_features + 1), ]

# create missing values
data_dev_miss <- ampute(data_dev, prop = 0.5, mech = "MCAR", 
                        patterns = missing_pattern)$amp
data_depl_miss <- ampute(data_depl, prop = 0.5, mech = "MCAR", 
                         patterns = missing_pattern)$amp

# set outcome to missing in the deployment set
data_depl_miss$fev <- NA
data_depl$fev <- NA

# Visualize missing data pattern
ggmice::plot_pattern(data_dev_miss)

## SCENARIO 1: Missing in Both Development and Deployment ----

# Impute using development set only
imp <- mice(data_dev_miss,
            m = 5, maxit = 5, seed = 1, 
            print = FALSE)

# Extract imputed data sets for development data
data_dev_imp <- complete(imp, "all")

# Fit models on imputed development data
formula_model <- fev ~ smoke + sex +  height + age  
fits <- lapply(data_dev_imp, function(x) lm(formula_model, data = x))

# impute the deployment data
imp_depl = mice.mids(imp, newdata = data_depl_miss)
data_depl_imp = complete(imp_depl, "all")

# Pool predictions
pool_preds <- predict_mi(object = fits, newdata = data_depl_imp, 
                         pool = TRUE, interval = "prediction", level = 0.95)
print(head(pool_preds))

## SCENARIO 2: Missing Only in Development ----
imp <- mice(data_dev_miss, m = 5, maxit = 5, seed = 1, 
            print = FALSE)
impdats <- complete(imp, "all")

# Fit models
fits <- lapply(impdats, function(x) lm(formula_model, data = x))

# Pool predictions on complete deployment data
pool_preds <- predict_mi(object = fits, newdata = data_depl, 
                         pool = TRUE, interval = "prediction", level = 0.95)
print(head(pool_preds))

## SCENARIO 3: Missing Only in Deployment ----

# Train imputation model
imp <- mice(data_dev_miss,
            m = 5, maxit = 5, seed = 1, 
            print = FALSE)

# Fit single model on complete development data
fit <- lm(formula_model, data = data_dev)

# Impute development datra
imp_depl = mice.mids(imp, newdata = data_depl_miss)
data_depl_imp = complete(imp_depl, "all")

# Pool predictions
pool_preds <- predict_mi(object = fit, newdata = data_depl_imp, 
                         pool = TRUE, interval = "prediction", level = 0.95)
print(head(pool_preds))


\end{lstlisting}

\section{Additional Results}
\label{App:res_ap}

\subsection{Multivariate normal predictors}

\begin{figure}
    \centering
    \includegraphics[width=0.8\linewidth]{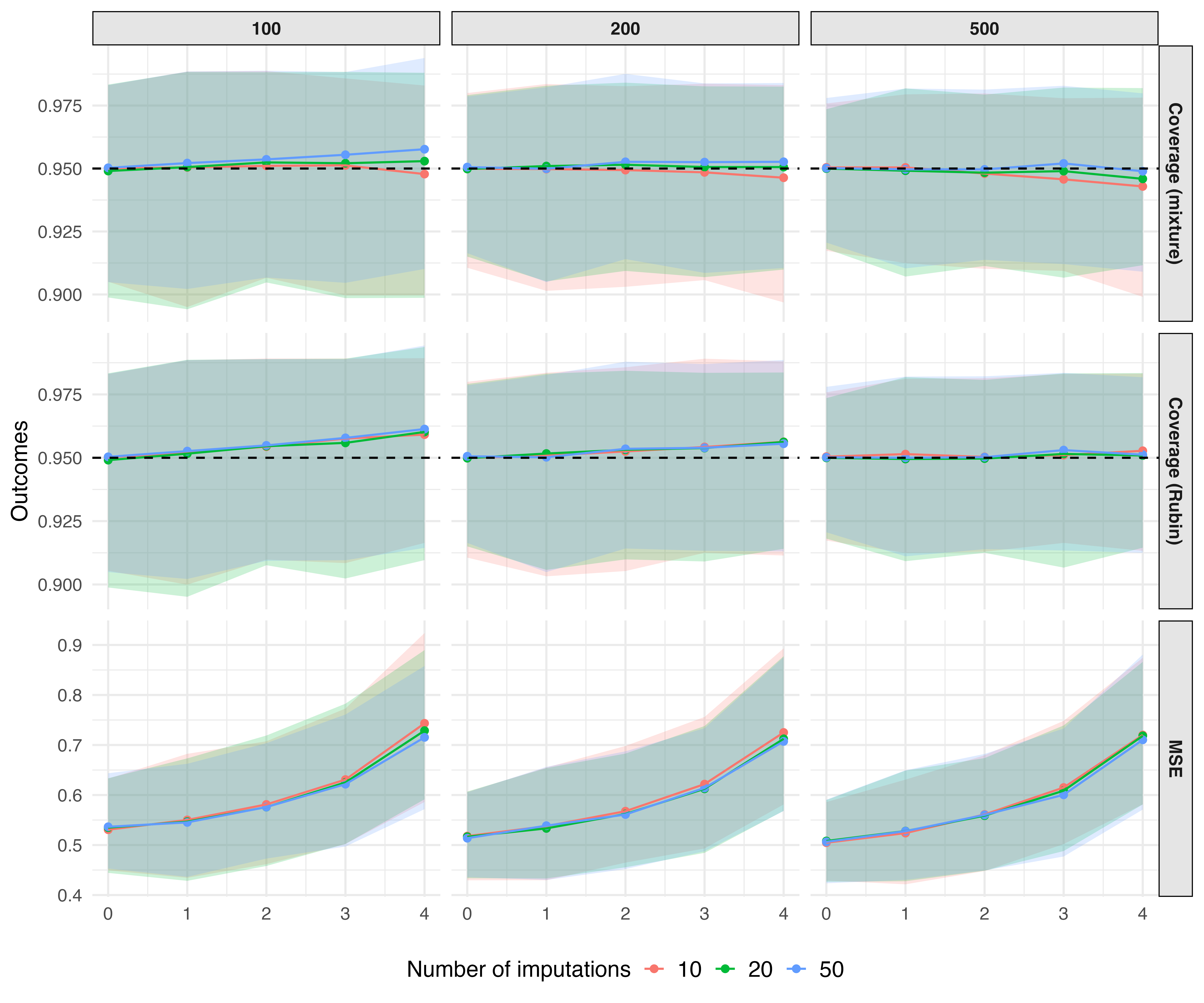}
    \caption{The conditional coverage of multiple imputation pooled as a mixture (top) and with Rubin's rules (middle), and its mean squared error (bottom), in the simulation with continuous predictors per number of missing predictors in the deployment case and per number of development samples, split by the number of imputations. All panels concern the setting with missingness only in the deployment phase; the correlations between predictors and the proportion of explained variance are both set to 0.5 and the missingness probability is set to 0.7. Bands show the 2.5\% and 97.5\% quantiles over the 500 replications; the dashed line is the nominal coverage of 0.95.} \label{fig:app_numberimp}
\end{figure}

\begin{figure}
    \centering
    \includegraphics[width=0.8\linewidth]{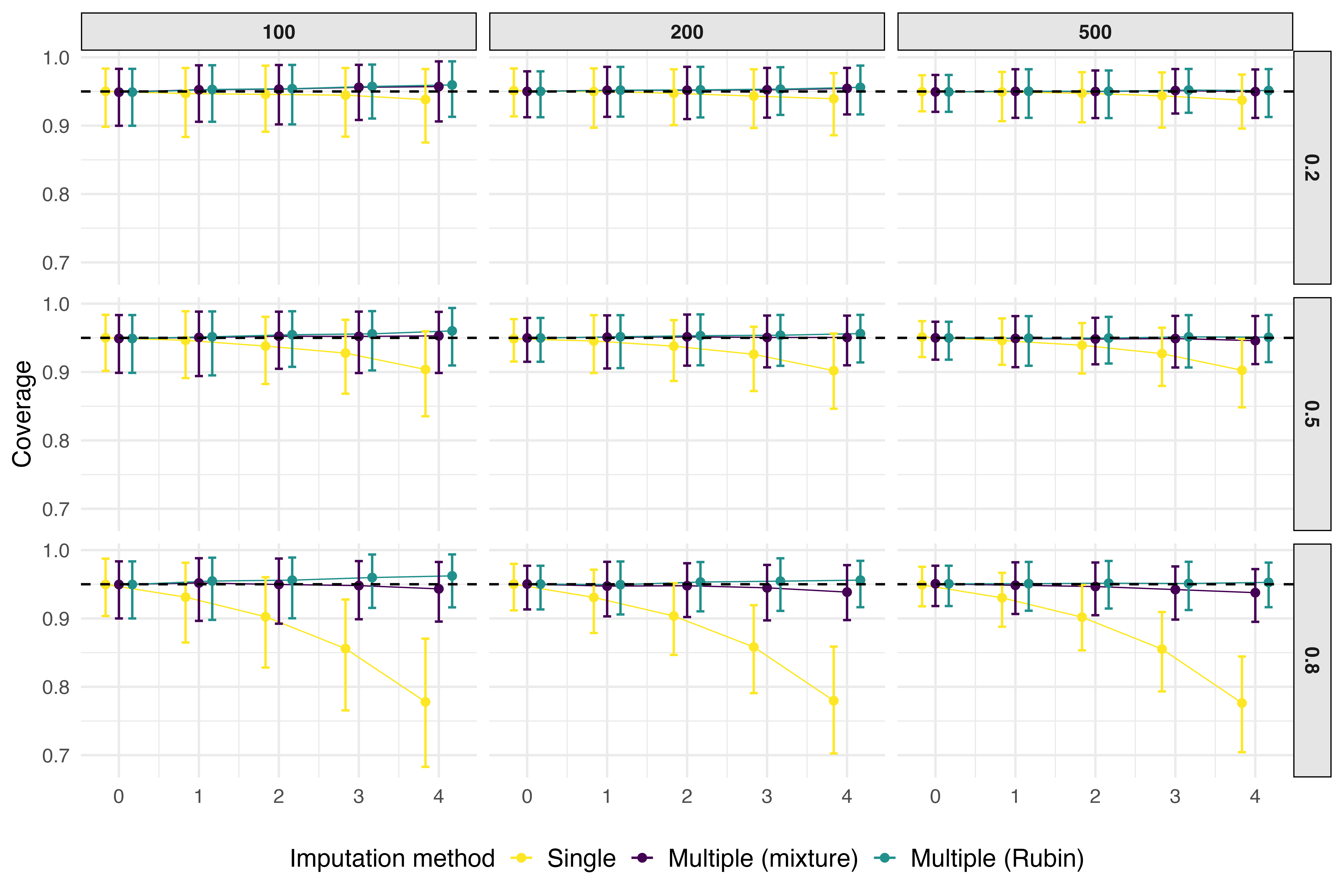}
    \caption{The conditional coverage in the simulation with continuous predictors per number of missing predictors in the deployment case and per number of development samples, split by the proportion of explained variance, for single imputation and multiple imputation pooled as a mixture or with Rubin's rules. All panels concern the setting with missingness only in the deployment phase; the correlations between predictors are set to 0.5, the missingness probability is set to 0.7 and the number of imputations is set to 20. Error bars show the 2.5\% and 97.5\% quantiles over the 500 replications.}
    \label{fig:app_r2}
\end{figure}

\begin{figure}
    \centering
    \includegraphics[width=0.8\linewidth]{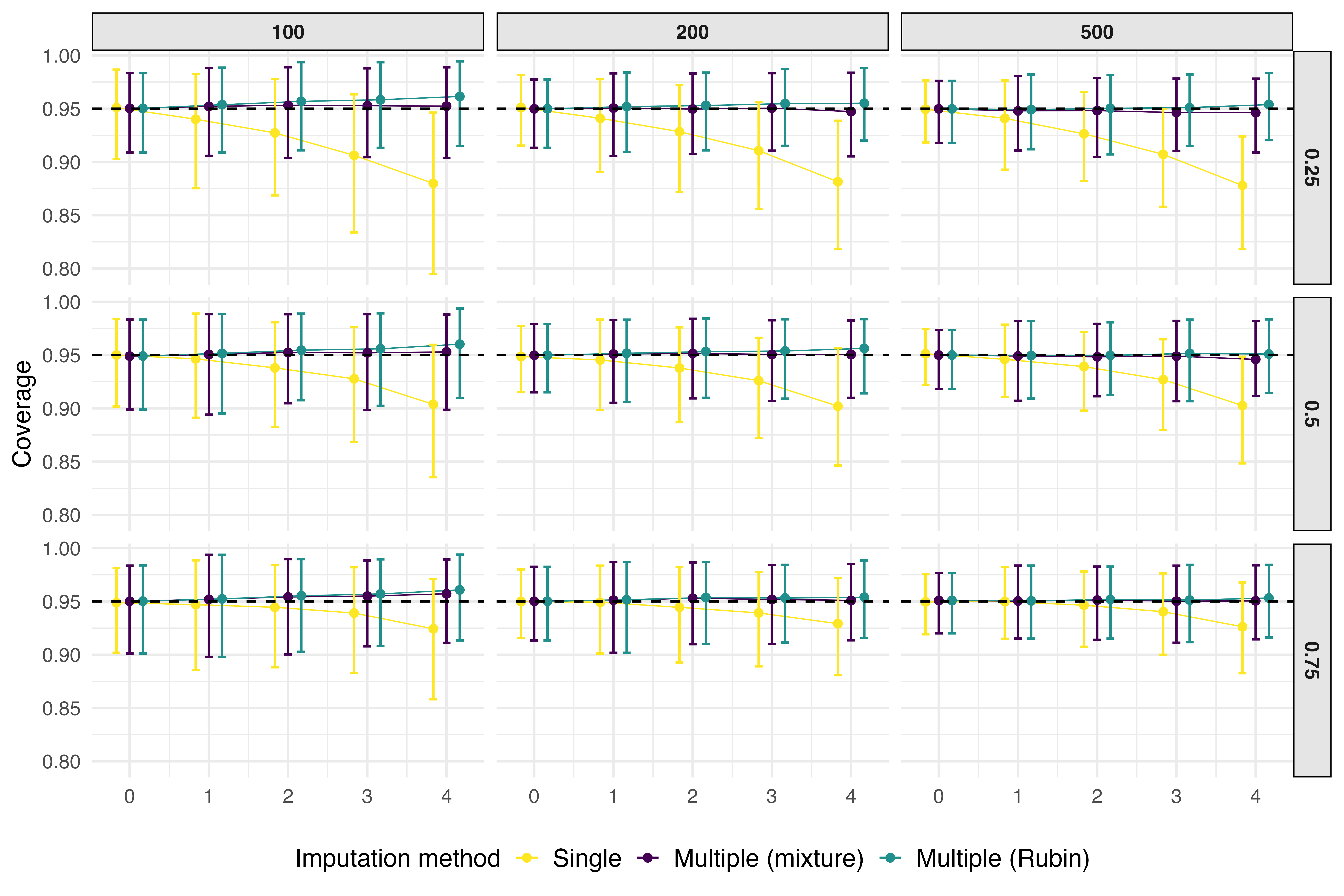}
    \caption{The conditional coverage in the simulation with continuous predictors per number of missing predictors in the deployment case and per number of development samples, split by the correlation between predictors, for single imputation and multiple imputation pooled as a mixture or with Rubin's rules. All panels concern the setting with missingness only in the deployment phase; the proportion of explained variance is set to 0.5, the missingness probability is set to 0.7 and the number of imputations is set to 20. Error bars show the 2.5\% and 97.5\% quantiles over the 500 replications.}
    \label{fig:app_rho}
\end{figure}

\begin{figure}[h]
    \centering
    \includegraphics[width=0.8\linewidth]{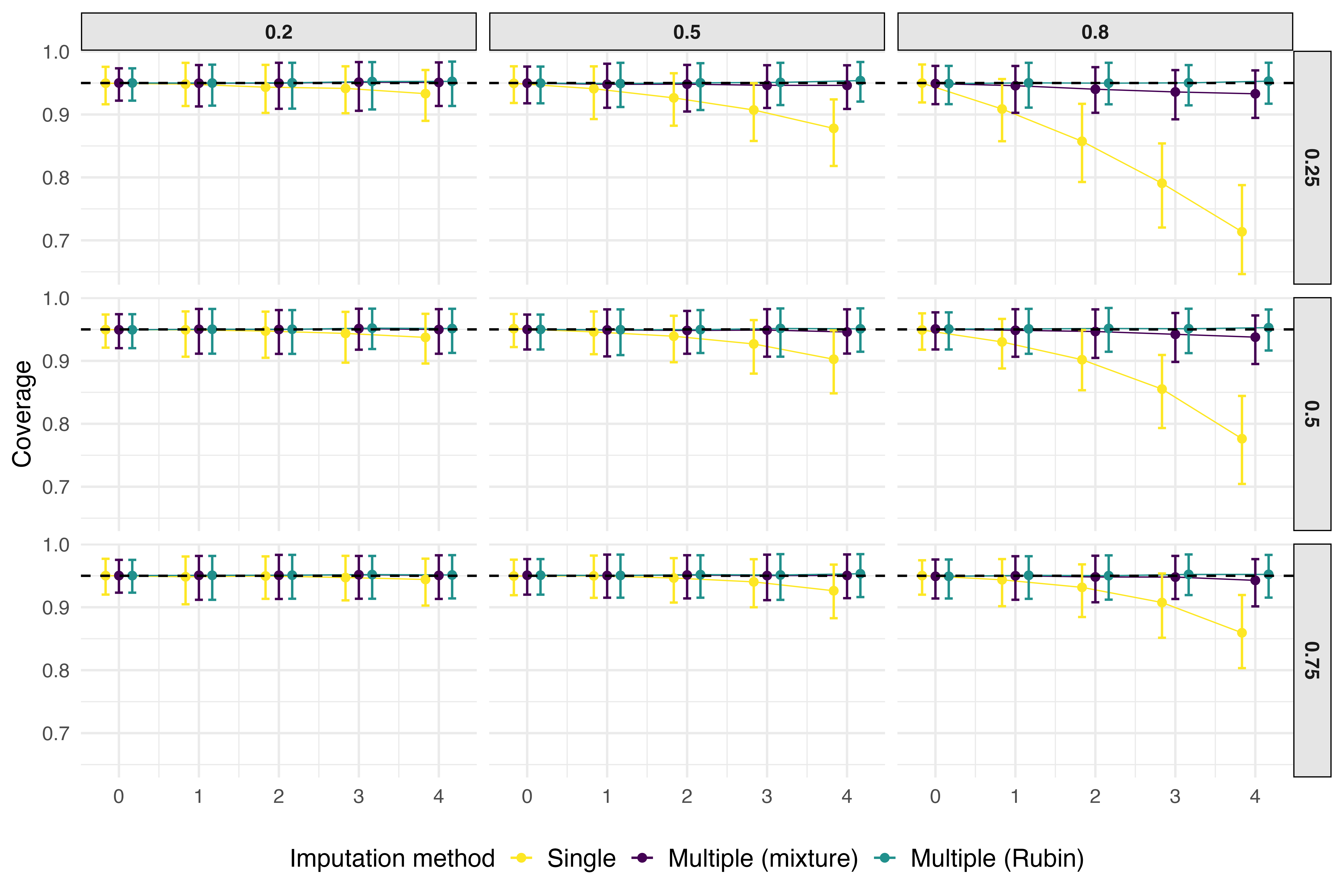}
    \caption{The conditional coverage in the simulation with continuous predictors per number of missing predictors in the deployment case for 500 development samples, split by the proportion of explained variance (columns) and the correlation between predictors (rows), for single imputation and multiple imputation pooled as a mixture or with Rubin's rules. All panels concern the setting with missingness only in the deployment phase; the missingness probability is set to 0.7 and the number of imputations is set to 20. Error bars show the 2.5\% and 97.5\% quantiles over the 500 replications.}
    \label{fig:app_r2_vs_rho}
\end{figure}

%\begin{figure}
    %\centering
    %\includegraphics[width=0.8\linewidth]{Figures/app_cov_probmiss.png}
    %\caption{The coverage split by the probability of missing between the X values and the number of samples in the development set, for single and multiple imputation. There are only missings in the deployment setting. The area indicates the 95\% empirical interval. Rho and R2 are set to 0.5, m is set to 10. }
    %\label{fig:app_probmiss}
%\end{figure}

\begin{figure}
    \centering
    \includegraphics[width=0.8\linewidth]{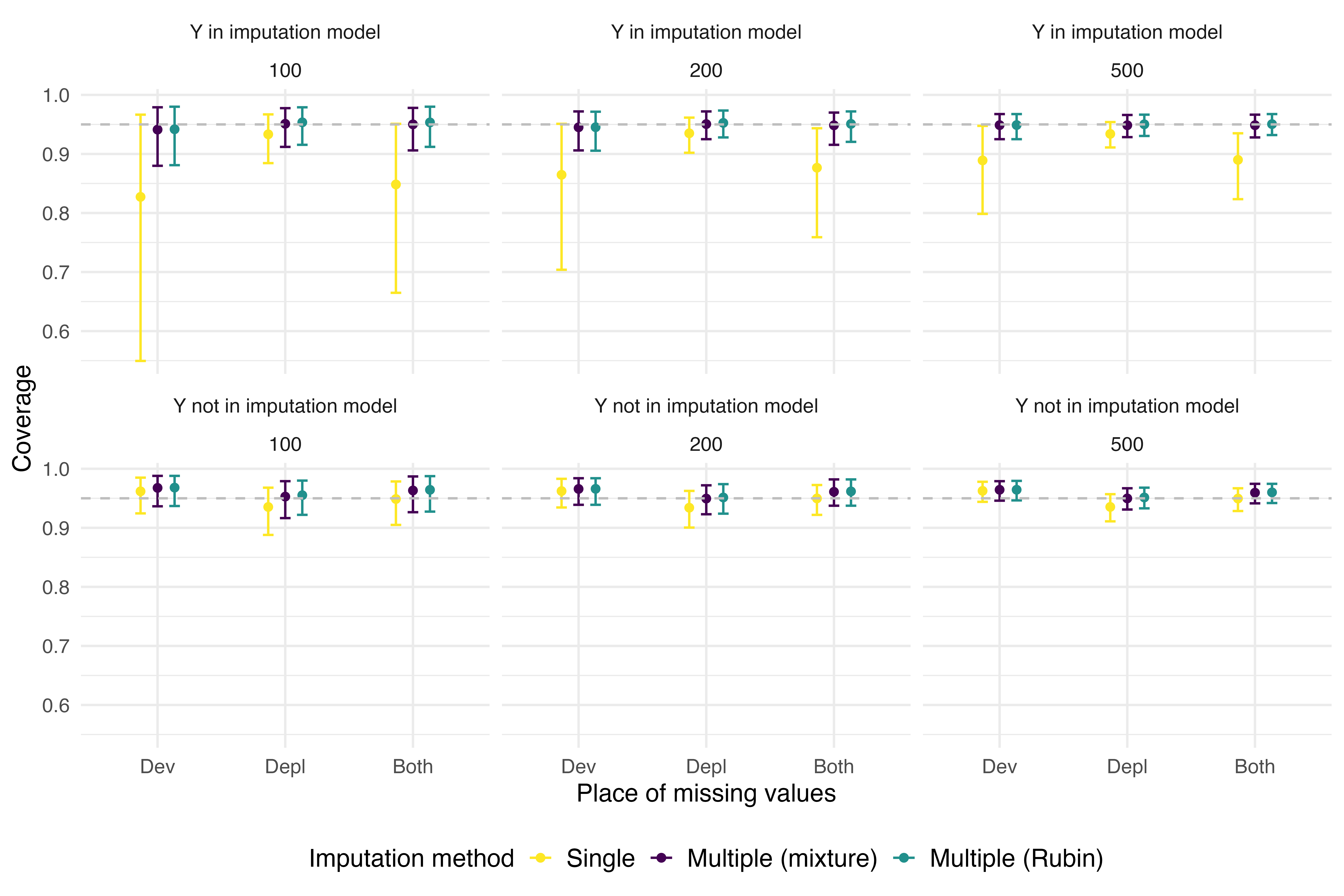}
    \caption{The marginal coverage in the simulation with continuous predictors per number of development samples, split by the location of the missing values and by whether the outcome is in the imputation model, for single imputation and multiple imputation pooled as a mixture or with Rubin's rules. The correlations between predictors and the proportion of explained variance are both set to 0.5, the missingness probability is set to 0.7 and the number of imputations is set to 20. Error bars show the 2.5\% and 97.5\% quantiles over the 500 replications.}
    \label{fig:app_cong}
\end{figure}

\begin{figure}
    \centering
    \includegraphics[width=0.8\linewidth]{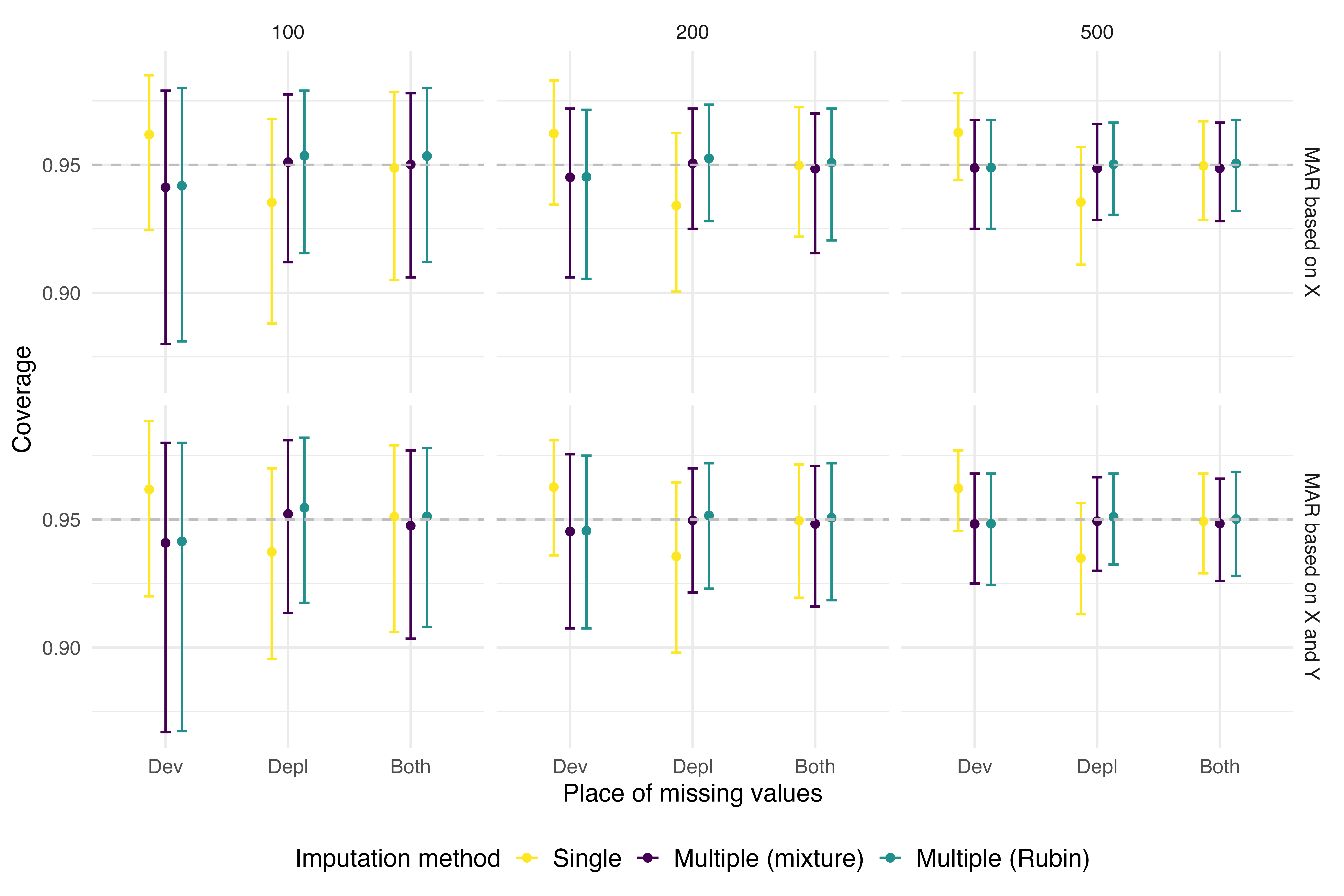}
\caption{The marginal coverage in the simulation with continuous predictors when the missingness depends on $X$ only (top) or on $X$ and $Y$ (bottom), split by the number of development samples and the location of the missing values, for single imputation (without the outcome in the imputation model) and multiple imputation (with the outcome) pooled as a mixture or with Rubin's rules. The correlations between predictors and the proportion of explained variance are both set to 0.5, the missingness probability is set to 0.7 and the number of imputations is set to 20. Error bars show the 2.5\% and 97.5\% quantiles over the 500 replications.}
    \label{fig:app_MAR_X_Y}
\end{figure}

\clearpage

\subsection{Binary predictor}

\begin{figure}[H]
    \centering
    \includegraphics[width=\linewidth]{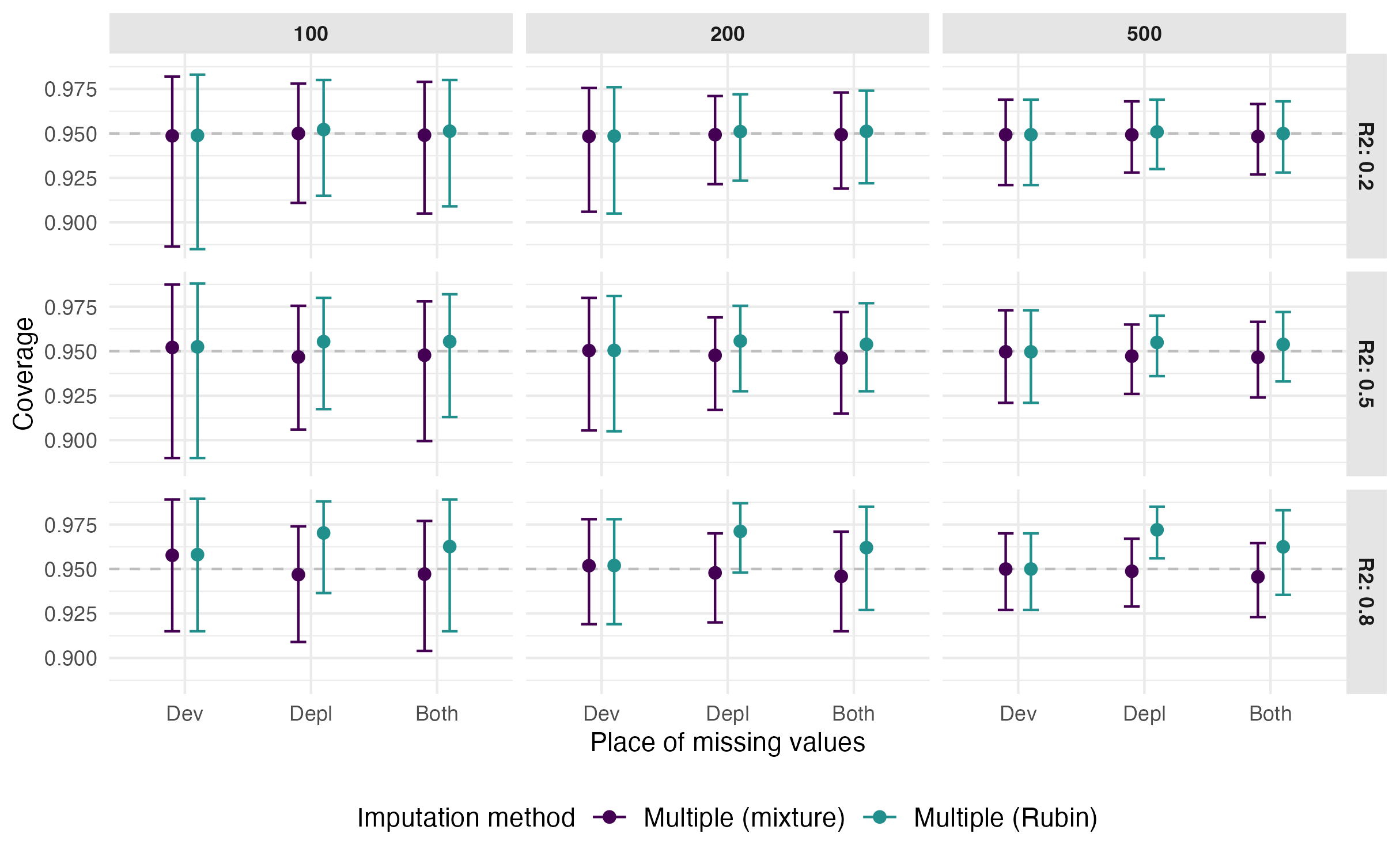}
    \caption{Prediction interval coverage in the simulation with a binary predictor for each sample size and type of pooling rule, split by the location of the missing values and the proportion of explained variance, averaged over the correlations between predictors, for $m = 20$ imputations and a missingness probability of 0.7. Error bars show the 2.5\% and 97.5\% quantiles over the replications.}
    \label{fig:bin_r2}
\end{figure}

\begin{figure}
    \centering
    \includegraphics[width=\linewidth]{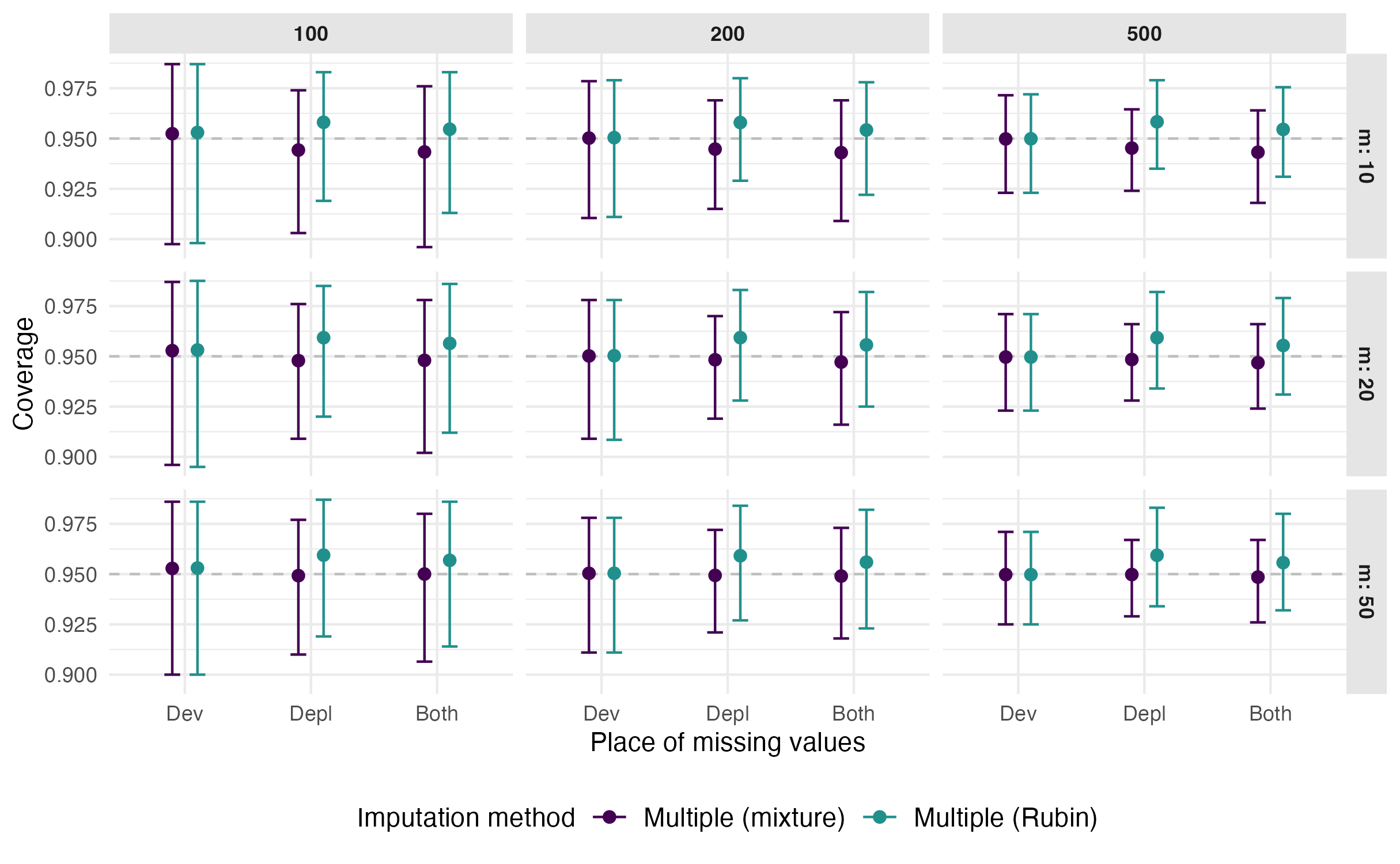}
    \caption{Prediction interval coverage in the simulation with a binary predictor for each sample size and type of pooling rule, split by the location of the missing values and the number of imputations, averaged over the correlations between predictors and the proportion of explained variance, for a missingness probability of 0.7. Error bars show the 2.5\% and 97.5\% quantiles over the replications.}
    \label{fig:bin_m}
\end{figure}

\begin{figure}
    \centering
    \includegraphics[width=\linewidth]{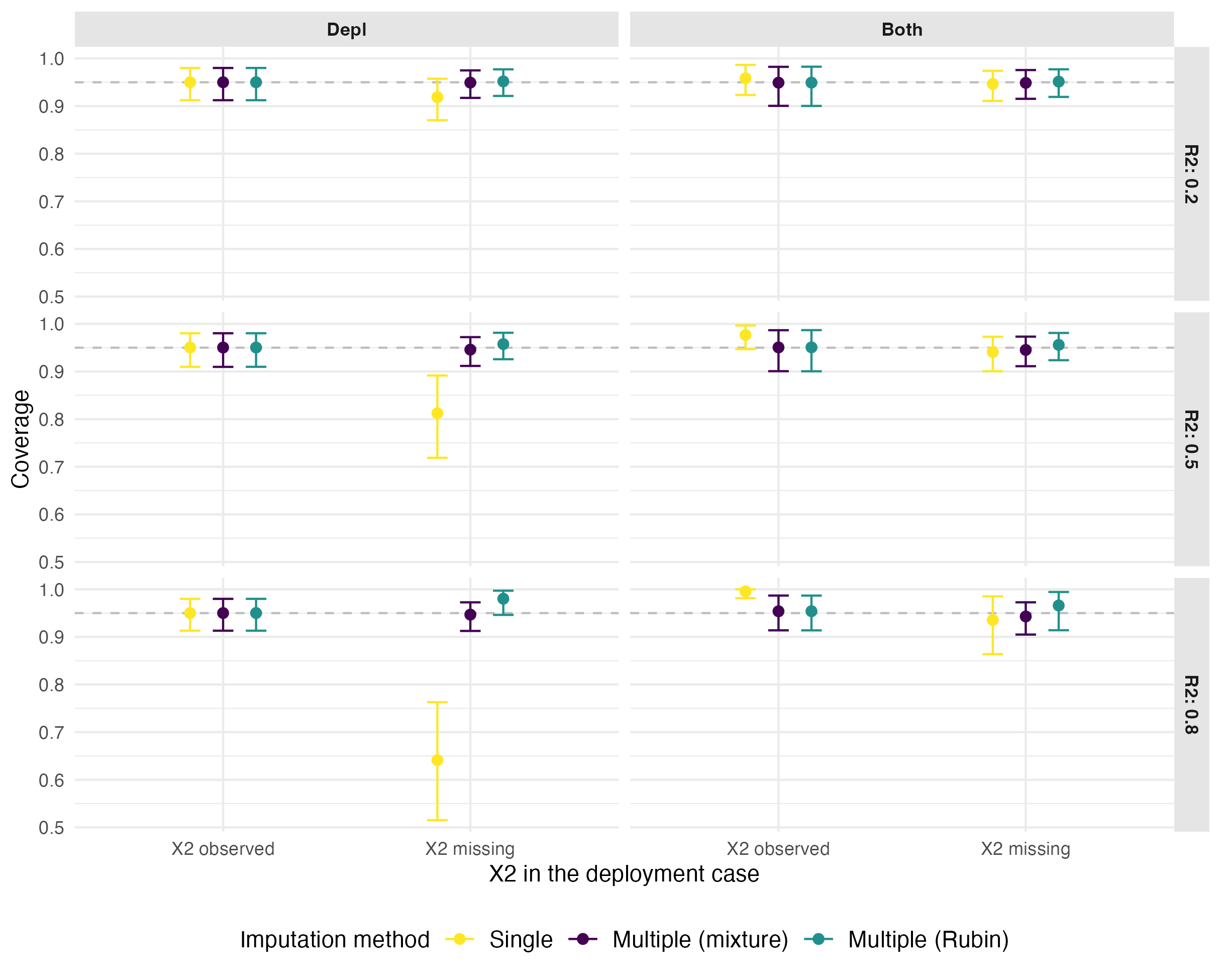}
    \caption{Conditional prediction interval coverage for deployment cases with $X_2$ observed or missing in the simulation with a binary predictor, split by the proportion of explained variance and the location of the missingness, for single imputation (most likely class) and multiple imputation pooled as a mixture or with Rubin's rules, averaged over the correlations between predictors and the sample sizes, for $m = 20$ imputations and a missingness probability of 0.7. Error bars show the 2.5\% and 97.5\% quantiles over the replications.}
    \label{fig:bin_condital}
\end{figure}

\begin{figure}
    \centering
    \includegraphics[width=\linewidth]{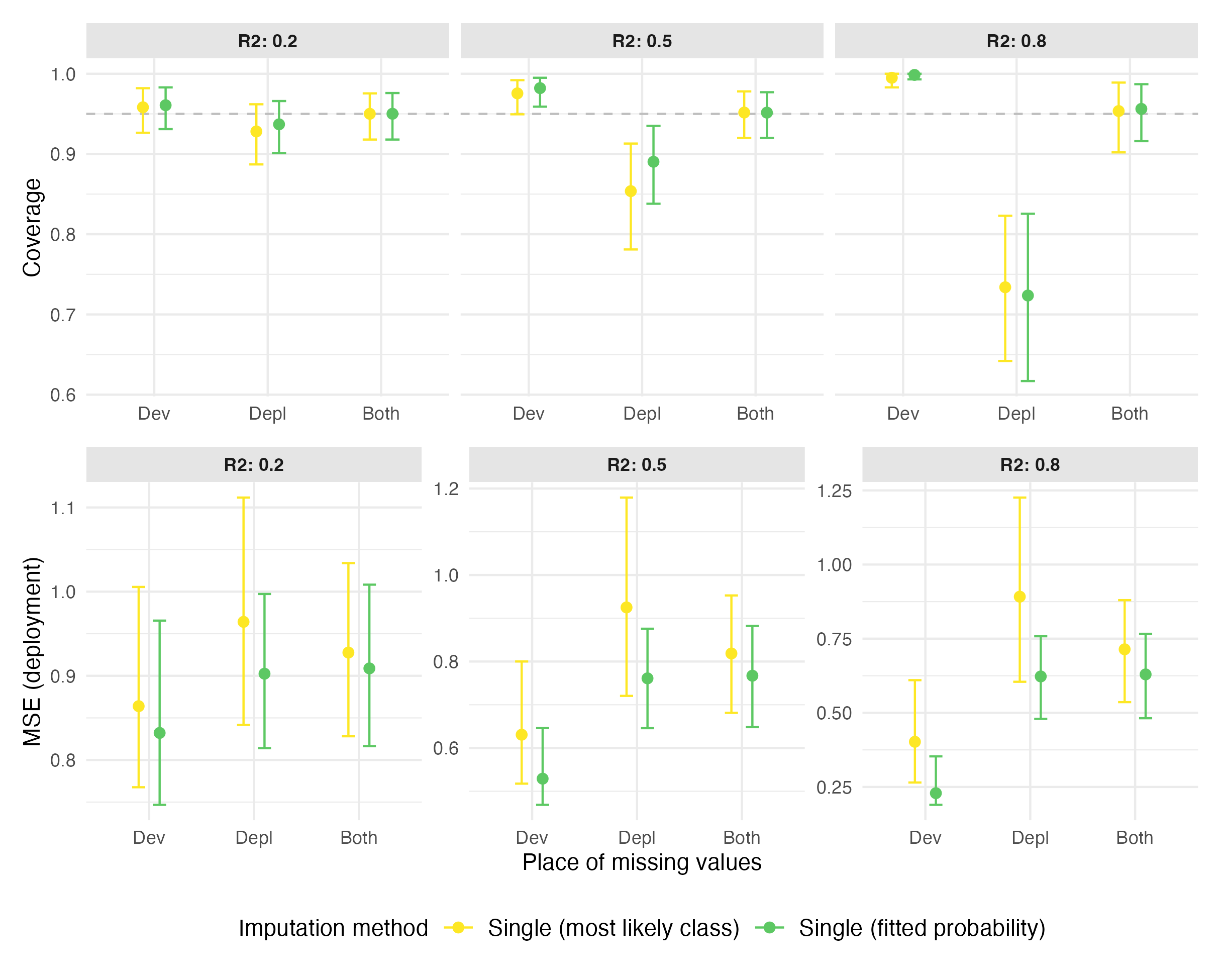}
    \caption{Prediction interval coverage (top) and mean squared error (bottom) in the simulation with a binary predictor for single imputation with the most likely class (conditional mode) or the fitted probability (conditional mean), split by the proportion of explained variance and the location of the missing values, averaged over the sample sizes and correlations between predictors, for a missingness probability of 0.7. Error bars show the 2.5\% and 97.5\% quantiles over the replications.}
    \label{fig:bin_prob_class}
\end{figure}

%\begin{figure}
    %\centering
    %\includegraphics[width=\linewidth]{Figures/binom_main_width.png}
    %\caption{The prediction interval width for the different settings by the R2.}
    %\label{fig:bin_piwidth}
%\end{figure}

\end{document}